\documentclass[pdflatex,sn-mathphys-ay]{sn-jnl}
\usepackage{longtable}
\usepackage{booktabs}
\usepackage{tabularx}
\usepackage{booktabs}
\usepackage{array}
\usepackage{graphicx}%
\usepackage{multirow}%
\usepackage{amsmath,amssymb,amsfonts}%
\usepackage{amsthm}%
\usepackage{mathrsfs}%
\usepackage[title]{appendix}%
\usepackage{xcolor}%
\usepackage{textcomp}%
\usepackage{manyfoot}%
\usepackage{booktabs}%
\usepackage{algorithm}%
\usepackage{algorithmicx}%
\usepackage{algpseudocode}%
\usepackage{listings}%
\usepackage{indentfirst}

\theoremstyle{thmstyleone}%
\theoremstyle{thmstyletwo}%

\theoremstyle{thmstylethree}%

\begin{document}

\title[Article Title]{Assessing School Vulnerability to Climate Extremes and Atmospheric Pollution: A Multi-hazard Geospatial Framework}


\author*{\fnm{Hajra} \sur{Javed}}\email{hajra.javed@lums.edu.pk}

\author[1]{\fnm{Asfra} \sur{Rizwan Toor}}\email{asfra.toor@lums.edu.pk}

\author[1]{\fnm{Nausherwan} \sur{Malik}}\email{nausherwan.malik@lums.edu.pk}

\author[2]{\fnm{Jessica} \sur{Albrent}}\email{jessica.albrent@lums.edu.pk}

\author[2]{\fnm{Muhammad Mansoor} \sur{Khan}}\email{mansoor.khan@lums.edu.pk}

\author[1]{\fnm{Zubair} \sur{Khalid}}\email{zubair.khalid@lums.edu.pk}

\affil*[1]{\orgdiv{School of Science and Engineering},
\orgname{Lahore University of Management Sciences},
\orgaddress{\city{Lahore}, \postcode{54792},
\state{Punjab}, \country{Pakistan}}}

\affil*[2]{\orgdiv{School of Education},
\orgname{Lahore University of Management Sciences},
\orgaddress{\city{Lahore}, \postcode{54792},
\state{Punjab}, \country{Pakistan}}}


\abstract{
Climate-related hazards and atmospheric pollution pose substantial challenges to
educational infrastructure, particularly in regions characterised by heterogeneous
environmental exposure and limited institutional coping capacity. This study
develops a multi-hazard geospatial framework for assessing environmental expo-
sure and institutional vulnerability at individual school locations. The framework
integrates gridded meteorological observations, multi-sensor satellite data and
administrative education records to assess extreme heat, extreme rainfall,
flood-related surface-water occurrence and wintertime atmospheric pollution.
Hazard-specific infrastructure and essential-service indicators are incorporated
to derive institutional vulnerability and intervention priorities where applica-
ble. The framework is demonstrated through its application to public schools
in Punjab, Pakistan. The findings reveal substantial spatial heterogeneity in
environmental exposure and institutional vulnerability, with contrasting geo-
graphical patterns across the assessed hazards. The cumulative multi-hazard
assessment integrates the four assessment pathways to distinguish absolute
intervention burdens from relative concentrations of high-priority institutions.
A school flood hazard index and a composite smog index provide complementary
perspectives on relative flood-related conditions and persistent atmospheric
pollution. External corroboration using official records supports the occurrence
of representative environmental hazard episodes. The findings demonstrate that
environmental exposure alone is insufficient to characterise institutional
vulnerability and that schools experiencing comparable environmental
conditions may require different adaptation interventions. By preserving
hazard-specific assessment pathways, the proposed framework provides a
modular and potentially transferable approach for institution-level hazard
screening, targeted infrastructure assessment and spatially differentiated
adaptation planning, supporting climate-responsive disaster risk reduction
in data-constrained education systems.
}




\maketitle 
\section{Introduction}\label{sec:introduction}

Climate change is altering the frequency, intensity and spatial 
distribution of extreme weather events, with significant implications 
for human populations, critical infrastructure and essential public 
services. The consequences of environmental hazards are determined 
not only by their physical characteristics but also by the distribution 
of exposed assets and the vulnerability of the systems in which they 
occur. Contemporary disaster risk research therefore emphasises the 
interaction between hazard, exposure and vulnerability, recognising 
that comparable environmental conditions can produce substantially 
different consequences across geographical and institutional settings. 
This distinction becomes particularly important in multi-hazard 
environments, where exposed systems encounter environmental stressors 
with different physical mechanisms, temporal characteristics and 
implications for risk reduction \citep{kappes2012,gill2014}.

Educational infrastructure constitutes an important component of this 
risk landscape. Schools accommodate populations that are particularly 
susceptible to environmental stressors while providing essential 
services that underpin human capital development and socioeconomic 
well-being. Climate-related educational disruption extends beyond 
physical infrastructure damage to encompass interruptions in attendance, 
learning continuity and educational attainment. \citet{prentice2024} 
identified multiple pathways through which climate change influences 
educational outcomes, including physiological stress, infrastructure 
damage and disruptions to household and institutional resources. 
Similarly, \citet{pal2023} highlight the multidimensional nature of 
school vulnerability and the importance of institutional resilience 
in maintaining educational continuity. The global scale of this 
challenge is reflected in estimates indicating that extreme climate 
events disrupted schooling for at least 242 million students across 
85 countries and territories in 2024 \citep{unicef2025}. These findings 
underscore the importance of incorporating educational infrastructure 
into disaster risk assessment and climate adaptation planning.

Extreme heat represents a significant threat to educational systems, 
particularly in regions characterised by high background temperatures 
and limited adaptive infrastructure. Elevated temperatures can impair 
learning through physiological stress, reduced concentration and 
unfavourable classroom conditions. \citet{park2020} demonstrated the 
negative effects of cumulative heat exposure on learning and the 
mitigating role of air conditioning, while subsequent international 
evidence established the relevance of heat exposure to educational 
performance across diverse geographical settings \citep{park2021}. 
These concerns are particularly relevant in South Asia, where heatwaves 
pose substantial challenges to populations with limited access to 
protective infrastructure and essential services \citep{sharma2022}. 
At the institutional level, the availability and functionality of 
electricity and drinking water represent important dimensions of 
coping capacity. Assessments based exclusively on ambient temperature 
may therefore inadequately distinguish schools experiencing comparable 
thermal exposure but differing infrastructure conditions.

Extreme rainfall and flooding introduce additional pathways of 
educational disruption through structural damage, drainage failure, 
sanitation deficiencies and restricted access to school facilities. 
Existing school vulnerability assessments have consequently emphasised 
physical infrastructure, emergency preparedness and essential-service 
functionality \citep{pal2023,macuha2023}. In Pakistan, 
\citet{shah2018} identified substantial deficiencies in flood emergency 
preparedness among schools in Khyber Pakhtunkhwa, while subsequent 
index-based research demonstrated geographical differences in the 
resilience of educational institutions to flooding \citep{shah2020}. 
Although extreme precipitation and flooding are closely related, 
precipitation intensity alone does not adequately represent local 
inundation conditions. Their assessment therefore requires 
complementary indicators that distinguish meteorological exposure, 
observed surface-water occurrence and infrastructure-related 
susceptibility.

Atmospheric pollution represents an additional environmental stressor 
relevant to educational environments. Although not exclusively 
climate-induced, severe pollution episodes are influenced by 
meteorological conditions and seasonal atmospheric dynamics. 
Epidemiological evidence has associated school-related air pollution 
exposure with adverse cognitive development among children 
\citep{sunyer2015}. This concern is particularly relevant in Punjab, 
where recurring wintertime smog constitutes a persistent environmental 
challenge. Long-term aerosol observations over Lahore have documented 
substantial seasonal variability in atmospheric composition, including 
the prevalence of absorbing aerosols associated with biomass burning 
and urban-industrial emissions during winter \citep{lahoreAerosol2024}. 
Incorporating atmospheric pollution alongside meteorological and 
hydrological hazards therefore broadens the assessment of environmental 
pressures affecting educational institutions, while requiring a 
distinction between atmospheric pollution indicators and direct 
measurements of individual exposure.

Multi-hazard assessment presents methodological challenges arising 
from differences in hazard characteristics, measurement scales, 
vulnerability mechanisms and potential interactions 
\citep{kappes2012,gill2014}. Composite indicators can facilitate 
spatial comparison and prioritisation, but their interpretation 
depends on indicator selection, normalisation, weighting and 
aggregation assumptions \citep{moreira2021,oecd2008}. For educational 
infrastructure, these considerations are particularly important 
because the institutional conditions influencing susceptibility to 
extreme heat may differ substantially from those governing 
vulnerability to intense rainfall or atmospheric pollution. 
Aggregation into a single vulnerability score may consequently 
obscure hazard-specific infrastructure requirements. Retaining 
complementary assessment pathways provides an alternative through 
which distinct environmental processes can inform coordinated 
intervention planning without assuming their equivalence or 
independence.

Advances in satellite remote sensing, gridded meteorological 
observations and geospatial information systems provide opportunities 
to extend environmental hazard assessment to individual infrastructure 
assets. Spatially continuous climate products facilitate the 
characterisation of meteorological extremes, while synthetic aperture 
radar observations provide complementary evidence of surface-water 
occurrence under cloud-covered conditions \citep{funk2015,roth2023}. 
Recent methodological developments have also demonstrated the 
potential of geospatial multi-criteria approaches for educational 
facility planning and school-level climate risk assessment 
\citep{unescoiiep2024,ortiz2026}. Nevertheless, linking environmental 
observations to school locations does not, in itself, account for 
differences in institutional coping capacity. Integrating georeferenced 
school inventories with infrastructure and essential-service records 
can provide a more differentiated basis for identifying intervention 
requirements, particularly where comprehensive field-based assessments 
are constrained by data and resource availability.

Pakistan provides a relevant setting for investigating these 
challenges because of its pronounced geographical variability in 
temperature and precipitation extremes \citep{saleem2023,hina2024}. 
The consequences of environmental hazards for educational 
infrastructure were demonstrated during the 2022 floods, which 
caused extensive damage to school facilities and interruptions to 
educational services \citep{pakistanPDNA2022,gul2024}. Within Punjab, 
recurrent extreme heat, monsoon rainfall, flooding and wintertime 
atmospheric pollution expose an extensive public-school network to 
heterogeneous environmental conditions. Differences in infrastructure 
quality and essential-service provision further reinforce the need 
for geographically differentiated approaches to educational 
adaptation and disaster risk reduction.

Despite increasing recognition of climate-related educational 
disruption, an important methodological challenge remains in 
translating spatial hazard information into institution-specific 
adaptation priorities. Educational outcome studies establish the 
consequences of environmental exposure, whereas school preparedness 
assessments characterise institutional conditions, often within 
individual hazard contexts. Emerging geospatial approaches extend 
the spatial coverage of educational risk assessment. However, 
integrating multi-source environmental observations with 
hazard-specific institutional indicators, while preserving the 
distinct interpretation of each assessment pathway, remains an 
important area for empirical investigation. This integration is 
particularly relevant in resource-constrained education systems 
requiring transparent and spatially differentiated approaches to 
infrastructure planning.

To address this challenge, we developed a multi-hazard geospatial framework for assessing environmental exposure and institutional vulnerability across educational infrastructure. The framework is designed to support geographically differentiated intervention planning across diverse environmental and institutional settings, with its empirical application demonstrated across public schools in Punjab, Pakistan.

The study seeks to address the following research questions:
\begin{enumerate}
    \item What are the spatiotemporal characteristics of extreme heat and extreme rainfall, and how does exposure to these hazards vary across individual school locations?
    
    \item How can meteorological exposure be integrated with hazard-specific infrastructure and essential-service indicators to differentiate institutional vulnerability and intervention requirements?
    
    \item How can multi-source satellite observations support school-level screening of flood-related hazards and wintertime atmospheric pollution?
    
    \item How do hazard-specific intervention priorities vary geographically across schools and administrative districts, and where do overlapping intervention requirements emerge?
\end{enumerate}

To address these questions, the study integrates gridded meteorological observations, multi-sensor satellite data and georeferenced administrative school records within a common analytical framework. Hazard-specific exposure indicators are combined with relevant institutional characteristics, where applicable, to derive school-level screening and prioritisation outputs. These outputs are subsequently examined at school and district levels to identify geographical disparities and overlapping intervention requirements.

The principal contributions of this study are threefold. First, it establishes an institution-centred geospatial framework that translates heterogeneous environmental observations into school-level exposure and vulnerability assessments. Second, it differentiates environmental exposure from institutional vulnerability through the incorporation of hazard-specific infrastructure and essential-service indicators, while preserving the distinct interpretation of individual assessment pathways. Third, it provides spatially differentiated decision-support
information for targeted infrastructure assessment, adaptation
planning and disaster preparedness through a non-compensatory
cumulative priority classification, while preserving the distinct
interpretation of hazard-specific assessment outputs and avoiding
the aggregation of heterogeneous environmental indicators into
a single composite risk score.

\section{Datasets and Multi-hazard Geospatial Framework}
\label{sec:Datasets and Framework}

\subsection{Data Sources and Requirements}
\label{subsec:data_sources}

The assessment integrated georeferenced school records,
administrative education data, gridded meteorological
observations and satellite-derived environmental products.
Dataset selection was guided by spatial and temporal
coverage, relevance to the respective hazard processes,
data quality and compatibility with school-level
geospatial analysis.

School coordinates and unique Education Management
Information System (EMIS) identifiers provided the
spatial reference for integrating environmental and
institutional information. Enrolment and infrastructure
indicators were obtained from Punjab's School Information
System (SIS), including the Data Standardization Framework
(DSF), and monthly school-monitoring records maintained
by the Program Monitoring and Implementation Unit (PMIU).

Extreme-temperature conditions were characterised using
daily maximum air temperature from CHIRTS-ERA5
\citep{CHIRTSERA5}. Daily precipitation from the Climate
Hazards Group InfraRed Precipitation with Station data
(CHIRPS) was used for extreme-rainfall identification
and rainfall-related exposure assessment
\citep{funk2015}. Flood-related surface-water evidence
was derived from Sentinel-1 Ground Range Detected (GRD)
synthetic aperture radar (SAR) observations. The JRC
Global Surface Water dataset was retained to mask
permanent water bodies, while the Shuttle Radar
Topography Mission (SRTM) digital elevation model
supported terrain characterisation and slope-based
filtering \citep{Torres2012,Pekel2016,Farr2007}.

Wintertime atmospheric pollution was characterised using
MODIS Multi-Angle Implementation of Atmospheric
Correction (MAIAC) aerosol optical depth (AOD) and
Sentinel-5P TROPOspheric Monitoring Instrument
(TROPOMI) observations of nitrogen dioxide (NO$_2$),
sulphur dioxide (SO$_2$), carbon monoxide (CO) and
ultraviolet aerosol index (AI). These complementary
indicators formed the input variables for the
PCA-based Composite Smog Index (CSI)
\citep{Lyapustin2018,Veefkind2012,JavedIGARSS2026}.

The analytical framework comprised four hazard-specific
assessment pathways: extreme heat, extreme rainfall,
flooding and atmospheric pollution. Heatwave and
rainfall assessments integrated environmental exposure
with school infrastructure conditions to derive
institutional vulnerability priorities. Flood hazard
was evaluated separately through the School Flood
Hazard Index (SFHI), combining CHIRPS-derived rainfall
exposure with Sentinel-1 surface-water evidence.
Smog exposure was characterised through the CSI and
subsequently examined in relation to school-level
institutional susceptibility using PMIU records. The datasets, their temporal and spatial characteristics,
and their respective analytical applications are
summarised in Table~\ref{tab:datasets}.

\begin{table*}[htbp]
\centering
\caption{Datasets, spatiotemporal characteristics and
analytical applications in the multi-hazard school
vulnerability assessment.}
\label{tab:datasets}

\footnotesize
\setlength{\tabcolsep}{4pt}
\renewcommand{\arraystretch}{1.25}

\begin{tabularx}{\textwidth}{
@{}
>{\raggedright\arraybackslash}p{0.15\textwidth}
>{\raggedright\arraybackslash}p{0.15\textwidth}
>{\raggedright\arraybackslash}p{0.18\textwidth}
>{\raggedright\arraybackslash}p{0.13\textwidth}
>{\raggedright\arraybackslash}X
@{}}

\toprule
\textbf{Dataset} &
\textbf{Source} &
\textbf{Temporal coverage} &
\textbf{Spatial resolution} &
\textbf{Analytical application} \\
\midrule

School locations &
Punjab school-location database &
2025; school-level coordinates &
Point locations &
Geospatial linkage of environmental observations
to individual schools \\

\addlinespace

SIS/DSF indicators &
Punjab School Education Department &
2025; school level &
School level &
Building condition and infrastructure
characterisation \\

\addlinespace

PMIU monitoring &
PMIU, Punjab &
2021--2026; monthly &
School level &
Enrolment, classroom functionality and
institutional susceptibility \\

\addlinespace

CHIRTS-ERA5 &
Climate Hazards Center &
2021--2026; daily &
$0.05^\circ$ ($\sim$5 km) &
Daily maximum air temperature and
heatwave identification \\

\addlinespace

CHIRPS Daily &
Climate Hazards Center &
1991--2020 reference;
2021--2025 assessment; daily &
$0.05^\circ$ ($\sim$5 km) &
Extreme-rainfall identification,
frequency, intensity and persistence;
rainfall component of SFHI \\

\addlinespace

Sentinel-1 GRD &
ESA/Copernicus &
2021--2026; satellite acquisitions &
Approximately 10 m &
Seasonal surface-water detection and
flood-frequency estimation \\

\addlinespace

JRC Global Surface Water &
European Commission JRC &
Historical surface-water record &
Approximately 30 m &
Identification and exclusion of
permanent surface-water bodies \\

\addlinespace

SRTM DEM &
NASA &
2000 elevation acquisition &
Approximately 30 m &
Terrain characterisation and
slope-based filtering \\

\addlinespace

MODIS MAIAC (MCD19A2) &
NASA &
2021--2025; daily retrievals &
1 km &
Aerosol optical depth for
composite smog assessment \\

\addlinespace

Sentinel-5P TROPOMI
(NO$_2$, SO$_2$, AI) &
ESA/Copernicus &
2021--2025; daily satellite observations &
Approximately
$3.5 \times 5.5$ km &
Atmospheric composition and
absorbing aerosol indicators
for CSI construction \\

\addlinespace

Sentinel-5P TROPOMI (CO) &
ESA/Copernicus &
2021--2025; daily satellite observations &
Approximately 7 km &
Carbon monoxide column observations
for CSI construction \\

\bottomrule
\end{tabularx}
\end{table*}

\subsection{Framework Architecture and Geospatial Integration}
\label{subsec:Framework_arch}

A master geospatial database was established to provide
a consistent institutional and spatial reference for
the multi-hazard assessment. Each school was represented
by its unique EMIS identifier and geographical coordinates.
Identifiers were retained as text fields to preserve
their original structure, including leading zeros.

School-location records were screened for duplicate
identifiers, missing or invalid coordinates and
locations outside the Punjab administrative boundary.
Records sharing identical coordinates were flagged
for inspection to distinguish genuine spatial
co-location from potential geocoding errors. Administrative attributes, including district, tehsil, school level and gender classification, were retained where available.

Daily environmental observations were spatially
linked to individual schools using point-based
extraction from the corresponding gridded datasets.
For each school, the environmental value associated
with its grid cell was extracted for each valid
observation date. This procedure retained the native
spatial support of the input products and avoided
implying finer-scale environmental information than
the source datasets provided.

Extracted environmental indicators were subsequently
linked to enrolment and infrastructure records through
EMIS identifiers. Where multiple administrative
observations were available, the selected reporting
period was retained to preserve temporal traceability.
Missing infrastructure values were treated as
unobserved information rather than evidence of
adequate or deficient facilities.

Quality control included verification of administrative
joins, duplicate-record identification, coordinate
consistency checks and assessment of missing or
inconsistent institutional attributes. The resulting
database provided a common school-level reference
for the heatwave, extreme-rainfall, flood and smog
assessments.

\section{Framework Application and Results}
\subsection{Study Area and Assessment Coverage}
\label{sec:study_area}

The proposed multi-hazard geospatial framework was applied to 
Punjab, Pakistan, to demonstrate its implementation within a 
geographically and climatically heterogeneous setting. The 
province is characterised by substantial spatial variability in 
temperature, precipitation and hydroclimatic extremes, alongside 
recurring episodes of wintertime atmospheric pollution. Its 
diverse environmental conditions and extensive public-school 
network provide a relevant setting for examining the applicability 
of the framework across varying hazard-exposure and institutional 
conditions.

Punjab was selected for the empirical application owing to the 
availability of georeferenced public-school locations and 
corresponding enrolment, infrastructure and essential-service 
records. The final analytical inventory comprised 52,196 public 
schools across 36 administrative districts, representing 
approximately 18.7 million enrolled students. Individual schools 
constituted the primary analytical units, while district-level 
aggregation facilitated the examination of geographical 
differences in environmental exposure, institutional vulnerability 
and intervention priorities.

For heatwave identification, the meteorological analysis extended across the broader Punjab–Sindh region to capture regional extreme-temperature episodes and their temporal characteristics. Subsequent school-level exposure extraction and institutional vulnerability assessment were restricted to public schools within Punjab. The School Flood Hazard Index (SFHI) was also computed across the combined Punjab–Sindh school population, with indicator normalisation and classification thresholds derived from the joint analytical domain. However, the flood-hazard results presented in this study are restricted to Punjab schools. The remaining hazard-specific assessments focused on Punjab.

The following subsections demonstrate the implementation of the 
proposed framework through four complementary assessment pathways: 
extreme heat, extreme rainfall, flood-related hazards and 
wintertime atmospheric pollution. Each pathway presents the 
hazard-specific analytical procedures and corresponding empirical 
findings, followed by cross-hazard comparisons and geographical 
prioritisation of intervention requirements.

\subsection{Heatwave Exposure and School Vulnerability}
\label{subsec:heatwave_results}

\subsubsection{Heatwave Identification and Exposure Assessment}

Heatwave exposure was characterised using daily maximum
air temperature ($T_{\max}$) from CHIRTS-ERA5 at an
approximate spatial resolution of $0.05^\circ$.
The gridded temperature record supported spatially
explicit identification of extreme-temperature
conditions across the broader Punjab--Sindh
analysis domain.

To account for spatial differences in background
temperature regimes, a grid-cell-specific percentile
threshold was employed. For each grid cell $g$,
the extreme-temperature threshold was defined as
the 95th percentile of daily maximum temperature
during the reference period:

\begin{equation}
T_{95,g} =
Q_{0.95}
\left(
\{T_{\max,g,t}:t\in T_{\mathrm{ref}}\}
\right),
\label{eq:heat_threshold}
\end{equation}

\noindent where $Q_{0.95}$ denotes the empirical 95th percentile and
$T_{\mathrm{ref}}$ represents the historical reference period
1999--2020. The percentile threshold was calculated
independently for each grid cell using daily maximum
temperature observations from the hot-season months
(April--September) pooled across the reference period.
This seasonal formulation accounts for spatial differences
in local temperature regimes while restricting the
reference distribution to the months in which extreme
heat exposure is most relevant. The resulting grid-cell-
specific thresholds were subsequently applied to the
assessment period (2021--June 2026).
Daily threshold exceedances were represented by
a binary indicator:

\begin{equation}
X_{g,t} =
\begin{cases}
1, & T_{\max,g,t}>T_{95,g},\\
0, & T_{\max,g,t}\leq T_{95,g},
\end{cases}
\label{eq:heat_exceedance}
\end{equation}

\noindent where $X_{g,t}$ indicates whether the local
extreme-temperature threshold was exceeded on
day $t$. The use of locally defined percentile
thresholds facilitates spatially comparable
identification of temperature extremes across
climatically heterogeneous regions
\citep{sharma2022,barriopedro2023}.

At each grid cell, consecutive daily exceedances
were grouped into maximal uninterrupted sequences.
A sequence was classified as a heatwave event when
the threshold was exceeded for at least three
consecutive days, consistent with established
percentile-based heatwave definitions
\citep{sharma2022,barriopedro2023}. The duration
of event $k$ at grid cell $g$ was calculated as:

\begin{equation}
d_{g,k} =
t_{g,k}^{\mathrm{end}}
-
t_{g,k}^{\mathrm{start}}
+1,
\qquad d_{g,k}\geq 3,
\label{eq:heat_duration}
\end{equation}

\noindent where $t_{g,k}^{\mathrm{start}}$ and
$t_{g,k}^{\mathrm{end}}$ denote the first and
last days of the qualifying sequence, respectively.

Daily heatwave footprints were delineated across
the broader meteorological analysis domain.
Temporally overlapping and spatially contiguous
heatwave footprints were examined to characterise
regional heatwave episodes. The resulting regional
event inventory described the timing and duration
of regional extreme-temperature episodes, whereas
the grid-cell-specific daily footprints were
retained for extracting school-level exposure
within Punjab.

Across the broader Punjab--Sindh meteorological
analysis domain, 17 regional heatwave events were
identified between 2021 and June 2026. Annual
occurrence was highest in 2025, with five events,
followed by three each in 2022, 2024 and 2026,
two in 2021 and one in 2023. Event duration ranged
from 3 to 20 days. The longest episode extended
from 15 May to 3 June 2024 (20 days), followed
by a 13-day event from 3 to 15 June 2022.
Most episodes occurred between April and June,
indicating a concentration of extreme-temperature
events during the pre-monsoon and early-summer
period.

Regional event occurrence was not treated as
uniform school-level exposure. Instead, exposure
was determined from the temperature conditions
at the grid cell containing each school's
geographical location.

Grid-cell heatwave footprints were linked to the Punjab
school-location database to derive school-specific daily
exposure histories. For each school $i$, the heatwave
indicator of its corresponding climate grid cell was
extracted for each observation date, producing a binary
exposure series $H_{i,t}$.

Cumulative heatwave exposure was quantified as:

\begin{equation}
HD_i =
\sum_{t=1}^{T} H_{i,t},
\label{eq:heat_days}
\end{equation}

\noindent where $T$ denotes the number of valid observation days
and $H_{i,t}=1$ indicates a qualifying heatwave day
at school $i$. The number of distinct heatwave episodes affecting
each school was calculated as:

\begin{equation}
HE_i =
\sum_{k=1}^{K}
\mathbb{I}(i\in E_k),
\label{eq:heat_events}
\end{equation}

\noindent where $E_k$ represents the set of school locations
exposed to regional episode $k$, and $\mathbb{I}(\cdot)$
is an indicator function equal to one when school $i$
was affected by that episode and zero otherwise. The longest consecutive heatwave duration was
calculated as:

\begin{equation}
LS_i =
\max_{k=1,\ldots,K_i}(d_{i,k}),
\label{eq:longest_spell}
\end{equation}

\noindent where $K_i$ denotes the number of qualifying episodes
affecting school $i$ and $d_{i,k}$ represents the
duration of episode $k$ at its location. For schools
without recorded qualifying episodes, $HE_i$ and
$LS_i$ were assigned zero. These indicators characterised cumulative
exposure, event recurrence and temporal persistence.
Annual and multi-year summaries were retained for
subsequent spatial and district-level analysis.

District-level aggregation identified Gujrat,
Hafizabad and Mandi Bahauddin as the districts
with the highest mean cumulative heatwave
exposure, at approximately 41 days per school.
Khanewal, Gujranwala, Sialkot and Sheikhupura
followed with approximately 40 days, while
Jhelum, Toba Tek Singh and Layyah recorded
approximately 39 days.

\subsubsection{Institutional Coping Capacity and Vulnerability Prioritisation}

Heatwave exposure was integrated with electricity and
drinking-water provision to assess institutional coping
capacity. Electricity was classified as adequate when
available and fully functional, partial when available
but not fully functional, and weak when unavailable
or non-functional.

Drinking-water provision was classified according to the recorded extent of provision, with wholly provided drinking water considered adequate. The indicator characterises the extent of service provision rather than drinking-water quality or potability. The combined institutional capacity was classified
as adequate only when both services were adequate,
and weak when both were weak. All remaining
combinations were assigned partial capacity.

Exposure and institutional capacity were integrated
through a five-category intervention-priority
classification. Priority 1 represented high exposure
with weak capacity; Priority 2, high exposure with
partial capacity; and Priority 3, high exposure
with adequate capacity. Under low or moderate
exposure, schools with weak or partial capacity
were assigned Priority 4, whereas those with
adequate capacity were assigned Priority 5.
Schools with missing core capacity information
remained unclassified.

Within each intervention-priority category, schools were ranked in descending order of cumulative heatwave days (\(HD_i\)). This ranking differentiated schools according to the magnitude of heatwave exposure without modifying their assigned intervention-priority classification.

\begin{figure}[htbp]
\centering
\includegraphics[width=\textwidth]
{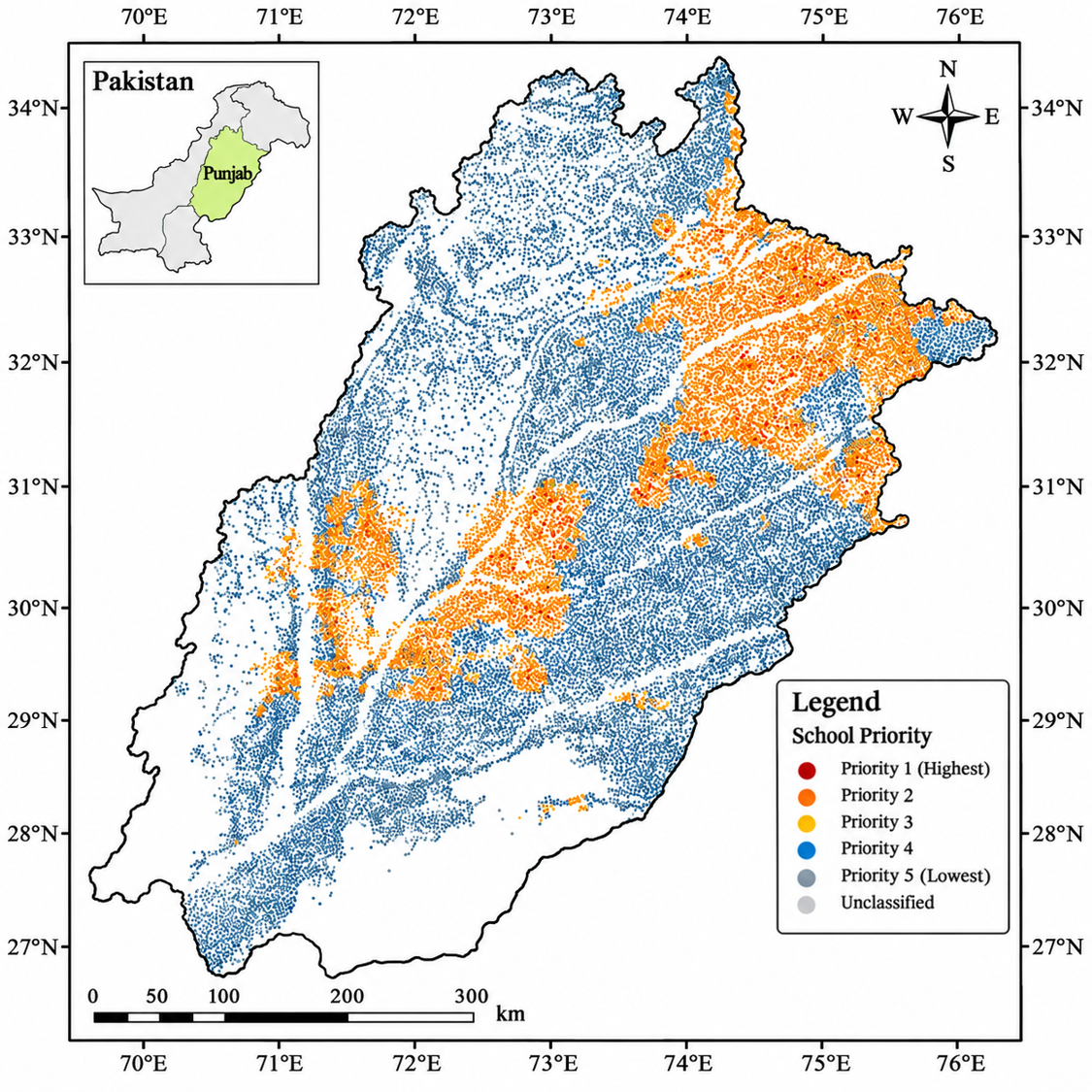}
\caption{Spatial distribution of heatwave-related
school vulnerability priorities across public
schools in Punjab, Pakistan.}
\label{fig:heat_priority}
\end{figure}

The spatial distribution of heatwave-related
school priorities (Fig.~\ref{fig:heat_priority})
revealed substantial geographical variation in
institutional vulnerability. Schools experiencing
comparable heatwave conditions were assigned
different priorities according to the availability
and functionality of electricity and drinking-water
services.

\subsection{Extreme-rainfall Exposure and School Vulnerability}
\label{subsec:rainfall_results}

\subsubsection{Extreme-rainfall Identification and Exposure Assessment}
\label{subsec:rainfall_method}

Extreme-rainfall exposure was characterised using daily
precipitation from CHIRPS. The dataset
combines satellite-derived precipitation estimates
with ground-based station observations, providing
spatially continuous rainfall estimates suitable for
climatological and event-based analysis
\citep{funk2015}.

The 1991--2020 period was adopted as the historical
reference climatology. Wet days were defined as
days receiving at least 1 mm of precipitation,
consistent with established precipitation-extremes
indices \citep{Alexander2006,Zhang2011}. For each
grid cell $g$, the extreme-rainfall threshold was
estimated as the 95th percentile of wet-day
precipitation:

\begin{equation}
P_{95,g} =
Q_{0.95}
\left(
\left\{
P_{g,t}:
P_{g,t}\geq 1,\;
t\in T_{\mathrm{ref}}
\right\}
\right),
\label{eq:rain_threshold}
\end{equation}

\noindent where $P_{g,t}$ denotes daily precipitation in
millimetres, $Q_{0.95}$ represents the empirical
95th percentile, and $T_{\mathrm{ref}}$ denotes
the 1991--2020 reference period.

An operational rainfall floor of 10 mm day$^{-1}$
was imposed alongside the grid-specific
95th-percentile threshold to prevent comparatively
small precipitation amounts from being classified
as extreme in relatively dry locations. The
effective threshold was therefore defined as:

\begin{equation}
P_{\mathrm{thr},g}=\max(P_{95,g},10),
\label{eq:rain_operational_threshold}
\end{equation}

\noindent where $P_{95,g}$ denotes the local 95th-percentile
wet-day precipitation threshold and the constant
10 represents the minimum daily rainfall in
millimetres. A daily observation was classified
as extreme when:

\begin{equation}
E_{g,t}=
\begin{cases}
1, & P_{g,t}\geq P_{\mathrm{thr},g},\\
0, & P_{g,t}<P_{\mathrm{thr},g},
\end{cases}
\label{eq:rain_event_indicator}
\end{equation}

\noindent where $P_{g,t}$ represents daily precipitation at
grid cell $g$ on day $t$. This lower-bound constraint
is consistent with the established ETCCDI R10mm
index for identifying heavy precipitation days,
while the percentile-based component accounts for
spatial differences in rainfall climatology
\citep{Alexander2006,Zhang2011,Alexander2019}.
The 10 mm threshold was treated as an operational
screening criterion rather than a universal
hydrological flood threshold. Daily exceedances were identified independently
for each grid cell and subsequently grouped into
regional rainfall events according to temporal
continuity and spatial extent.

The resulting CHIRPS-based event inventory comprised
46 regional extreme-rainfall events during 2021--2025.
Their spatial footprints varied considerably,
producing substantial differences in the numbers
of schools and enrolled students intersecting
individual events. School-level exposure was
therefore evaluated using event-specific spatial
footprints rather than assuming uniform exposure
across the province.

Identified rainfall-event footprints were spatially
intersected with school locations to derive
event-specific exposure histories. Event-exposure
frequency for school $i$ was calculated as:

\begin{equation}
EF_i =
\frac{N_{i,\mathrm{exp}}}{N_{\mathrm{events}}}
\times 100,
\label{eq:rain_frequency}
\end{equation}

\noindent where $N_{i,\mathrm{exp}}$ denotes the number of
events affecting school $i$, and
$N_{\mathrm{events}}=46$ represents the identified
event inventory.

Rainfall intensity was characterised by maximum
daily rainfall ($MDR_i$) and maximum three-day
accumulation ($M3DR_i$), while persistence was
represented by cumulative extreme-rainfall days
($CED_i$) and the longest consecutive spell
($LCD_i$). To harmonise their measurement scales,
empirical percentile ranks were calculated across
the school population. The three components were
defined as:

\begin{equation}
F_i=Q(EF_i), \qquad
I_i=\frac{Q(MDR_i)+Q(M3DR_i)}{2},
\label{eq:rain_components}
\end{equation}

\begin{equation}
S_i=\frac{Q(CED_i)+Q(LCD_i)}{2},
\label{eq:rain_persistence}
\end{equation}

\noindent where $Q(\cdot)$ denotes the empirical percentile
rank on a 0--100 scale. The composite rainfall
exposure score (RES) was calculated using equal
component weights:

\begin{equation}
RES_i=\frac{F_i+I_i+S_i}{3},
\qquad 0\leq RES_i\leq100.
\label{eq:rain_exposure_score}
\end{equation}

The use of relative percentile-based indicators
facilitates the comparison of rainfall extremes
across spatially heterogeneous locations
\citep{Alexander2006,Zhang2011}. Schools without
recorded exposure were retained as a separate
zero-exposure category. The remaining schools
were classified as low, moderate or high exposure
using the 33rd and 67th percentiles of the RES
distribution.

\begin{figure}[htbp]
\centering
\includegraphics[width=\textwidth]
{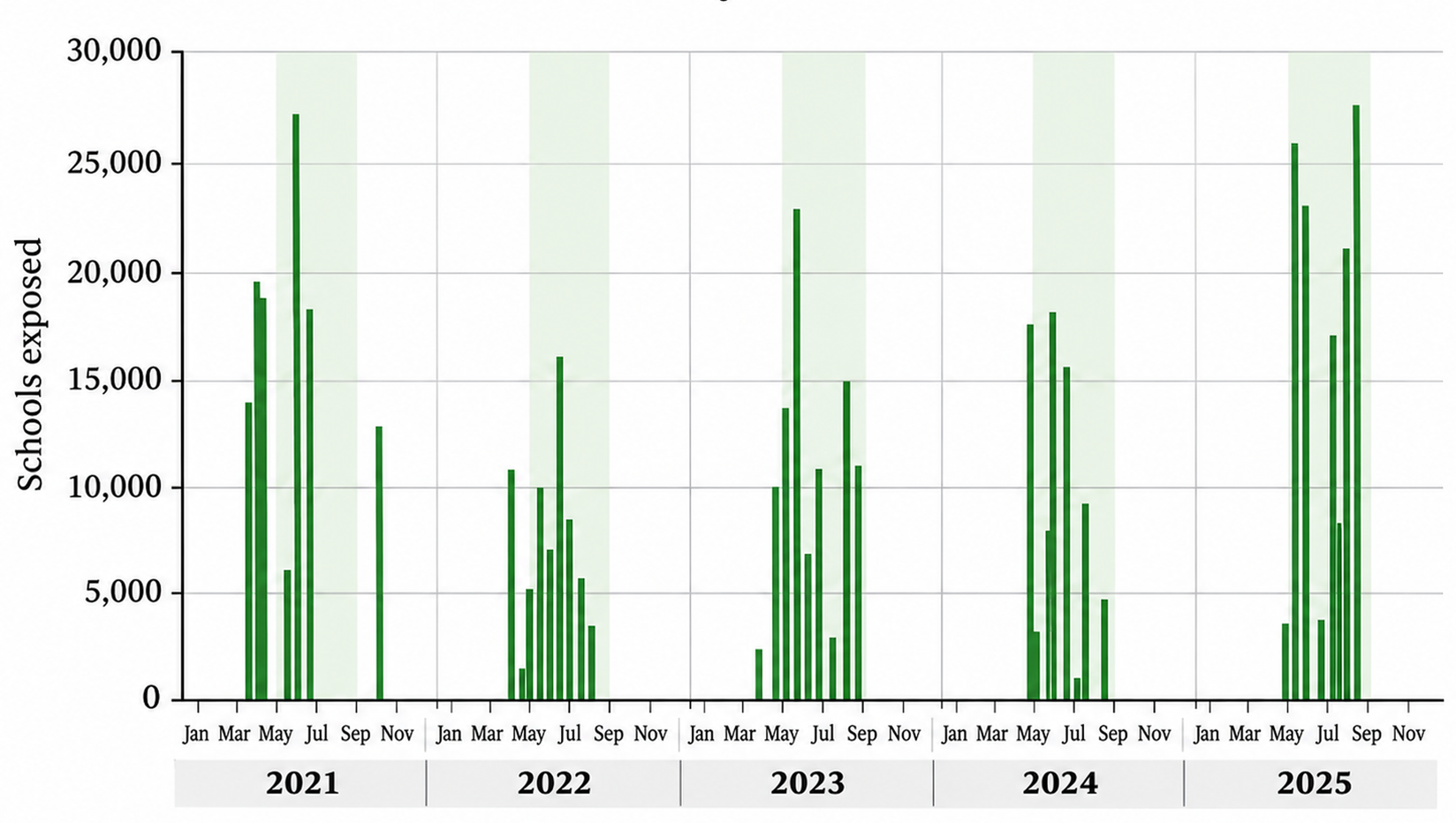}
\caption{Temporal distribution of the 46 identified
regional extreme-rainfall events during 2021--2025.}
\label{fig:rainfall_timeline}
\end{figure}

The geographical and population impacts of
individual rainfall events were characterised using
the number of exposed schools and their associated
enrolment. For event $e$, these measures were
calculated as:

\begin{equation}
N_e=\sum_{i=1}^{N}\mathbb{I}(E_{i,e}=1),
\qquad
S_e=\sum_{i=1}^{N}ENR_i\mathbb{I}(E_{i,e}=1),
\label{eq:event_impact}
\end{equation}

\noindent where $E_{i,e}$ indicates whether school $i$ was
exposed to event $e$, and $ENR_i$ denotes its
enrolment. Events were ranked by the number of
exposed schools, with exposed enrolment and
maximum three-day rainfall retained as
complementary exposure indicators. The five
highest-ranking events were selected for
comparative event-level visualisation. The temporal distribution of the identified
extreme-rainfall events is presented in
Fig.~\ref{fig:rainfall_timeline}.

District-level comparisons identified Narowal,
Lahore and Sialkot as having the highest mean
cumulative extreme-rainfall exposure, at
approximately 22 days per school. Gujrat
followed with 21 days, while Sheikhupura,
Jhelum and Hafizabad recorded approximately
20 days. Gujranwala, Mandi Bahauddin and
Kasur recorded approximately 19 days.

The geographical distribution differed from
the heatwave pattern. Narowal and Lahore
exhibited particularly high rainfall exposure,
whereas Gujrat, Hafizabad and Mandi Bahauddin
recorded the highest mean heatwave exposure.
Sialkot featured prominently in both assessments,
demonstrating the spatial variability of
hazard-specific exposure across the province.

\subsubsection{Institutional Coping Capacity and Vulnerability Prioritisation}

Institutional coping capacity was assessed across four infrastructure dimensions: building condition, learning-space continuity, sanitation and drinking-water provision. These dimensions reflect the importance of physical infrastructure and essential services in maintaining educational continuity during climate-related hazards \citep{pal2023,macuha2023}. Drainage was excluded from the assessment because corresponding PMIU data were available for only 0.04\% of schools.

Learning-space continuity and sanitation were
evaluated through functional-facility ratios:

\begin{equation}
FCR_i=\frac{FC_i}{TC_i},
\qquad
TFR_i=\frac{FT_i}{TT_i},
\label{eq:facility_ratios}
\end{equation}

\noindent where $FC_i$ and $TC_i$ denote functional and total
classrooms, respectively, and $FT_i$ and $TT_i$
represent functional and total toilets.

Learning-space capacity was classified as adequate when at least 90\% of classrooms were functional. Partial capacity corresponded to classroom functionality of at least 70\% but below 90\%, while functionality below 70\% indicated weak capacity.

Sanitation was adequate when at least 90\% of
toilets were functional and at least one functional
toilet was available. Partial status represented
50\% to less than 90\% functionality, while lower
functionality or the absence of functional toilets
indicated weak capacity. Building condition was assessed using the corresponding administrative infrastructure indicator. Drinking-water capacity was assessed according to the recorded extent of water provision.

The four infrastructure dimensions were assigned ordinal scores of 2 (adequate), 1 (partial) and 0 (weak). Aggregate institutional coping capacity was calculated as:

\begin{equation}
CC_i = \sum_{j=1}^{4} C_{ij},
\qquad 0 \leq CC_i \leq 8
\label{eq:coping_capacity}
\end{equation}

\noindent where \(C_{ij}\) denotes the ordinal capacity score of infrastructure dimension \(j\) for school \(i\). Adequate institutional coping capacity required a cumulative score of 8, indicating adequate conditions across all four infrastructure dimensions.

Rainfall exposure and institutional capacity were
combined to assign five intervention priorities.
High-exposure schools were classified as P1, P2
or P3 according to weak, partial or adequate
capacity, respectively. Schools with low or
moderate exposure were assigned P4 when capacity
was weak or partial, and P5 when capacity was
adequate.

Within each intervention-priority category, schools were ranked in descending order of the Rainfall Exposure Score (RES), enabling differentiation according to the combined frequency, intensity and persistence of extreme-rainfall exposure without altering the underlying priority classification.

\begin{figure}[htbp]
\centering
\includegraphics[width=\textwidth]
{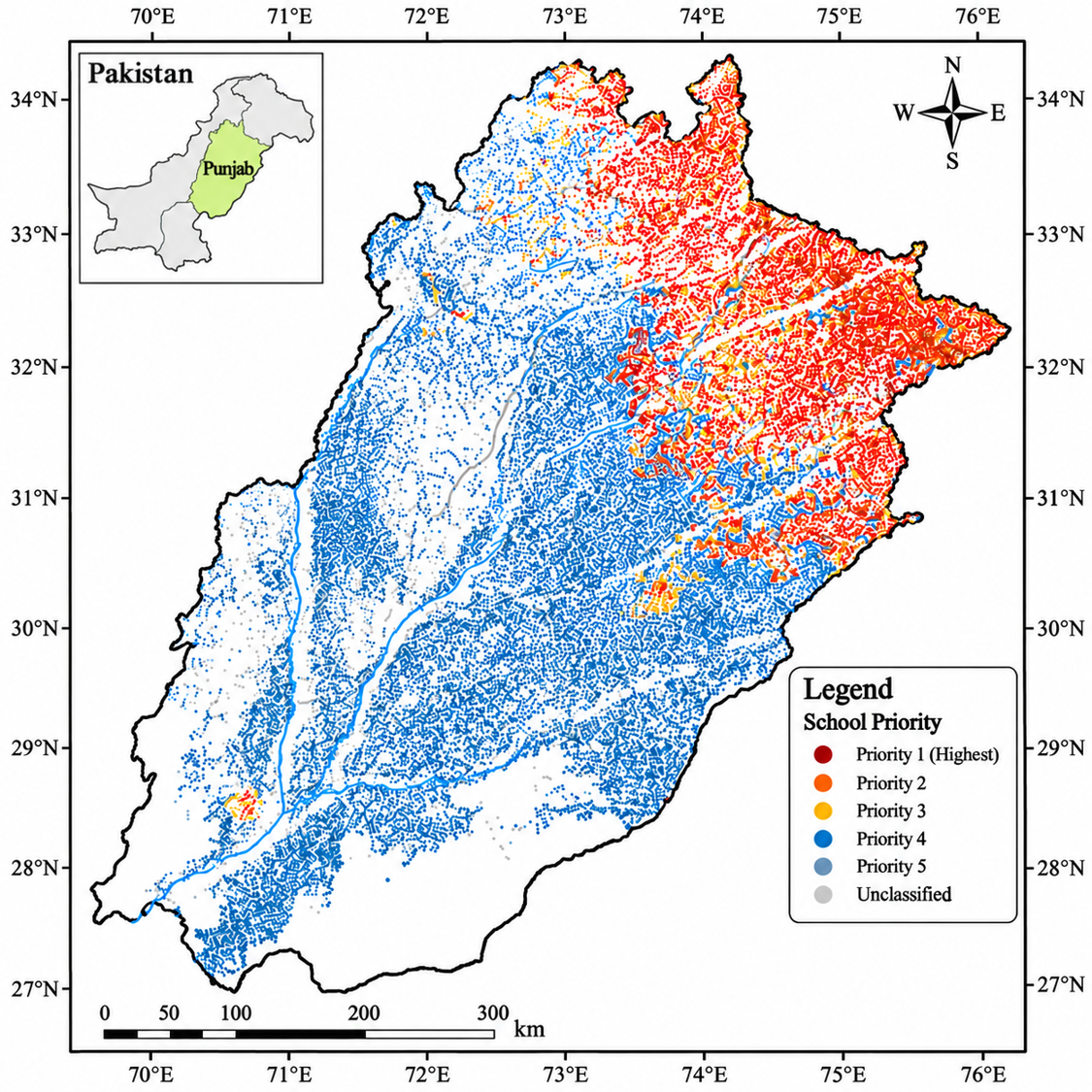}
\caption{Spatial distribution of extreme-rainfall-related
school vulnerability priorities across public
schools in Punjab, Pakistan.}
\label{fig:rain_priority}
\end{figure}

The spatial distribution of rainfall-related
school priorities (Fig.~\ref{fig:rain_priority})
revealed geographically differentiated patterns
of institutional vulnerability. Higher intervention
priorities were concentrated across northern and
northeastern Punjab and selected central locations,
whereas lower priorities were more prevalent
across several parts of southern Punjab.

\subsection{School-level Flood Hazard Assessment}
\label{subsec:flood_results}

\subsubsection{Satellite-derived Flood Evidence}
\label{subsec:flood_method}

Flood-related surface-water conditions were assessed
using Sentinel-1 GRD SAR observations acquired during
2021--2026. Both VV and VH polarisation observations
were considered. The C-band SAR sensor provides
cloud-independent observations, making it suitable
for monitoring surface-water changes during the
monsoon season \citep{Torres2012,roth2023}.

Seasonal dry-period and monsoon-period observations
were compared to identify backscatter changes
consistent with temporary surface-water occurrence.
The JRC Global Surface Water dataset was used to
mask established permanent-water bodies
\citep{Pekel2016}. SRTM elevation and derived slope
information supported terrain-based filtering.
These procedures reduced potential confusion
between persistent water, topographic effects
and temporary inundation. Nevertheless, SAR-based
water detection remains subject to limitations
associated with vegetation, urban surfaces and
radar geometry \citep{Zhao2021,roth2023}.

The retained observations were interpreted as
flood-related surface-water evidence rather than
direct measurements of inundation depth, duration
or flood damage. Seasonal surface-water observations were spatially linked to georeferenced school locations. Satellite-derived flood frequency was quantified as the cumulative number of assessed observation periods exhibiting flood-related surface-water evidence at each school location:

\begin{equation}
FF_i = N_{i,\mathrm{flood}},
\qquad FF_i \in \{0,1,\ldots,6\}
\label{eq:flood_frequency}
\end{equation}

\noindent where $N_{i,\mathrm{flood}}$ denotes the number of assessed observation periods exhibiting flood-related surface-water evidence at school \(i\). Across the combined Punjab–Sindh analytical domain, observed satellite-derived flood frequency ranged from zero to six.

\subsubsection{School flood hazard index (SFHI) and Spatial Distribution}
The SFHI integrates CHIRPS-derived extreme-rainfall event frequency and Sentinel-1-derived flood-related surface-water occurrence. The rainfall and satellite-derived components were harmonised to a common 0–1 interval using component-specific normalisation procedures. The rainfall component was calculated as the proportion of the 46 identified extreme-rainfall events affecting each school:

\begin{equation}
R_i = \frac{N_{i,\mathrm{exp}}}{46}
\label{eq:rainfall_normalisation}
\end{equation}

\noindent where \(N_{i,\mathrm{exp}}\) represents the number of extreme-rainfall events affecting school \(i\). The satellite-derived flood-frequency component was min–max normalised across the combined Punjab–Sindh analytical domain:

\begin{equation}
F_i =
\frac{FF_i-FF_{\min}}
{FF_{\max}-FF_{\min}}
\label{eq:flood_normalisation}
\end{equation}

The maximum observed satellite-derived flood frequency was six in Sindh and three in Punjab. As normalisation was performed across the combined Punjab–Sindh analytical domain, the maximum normalised satellite-derived flood-frequency score among Punjab schools was 0.5. The two normalised components were integrated using a weighted additive formulation, assigning 70\% weight to extreme-rainfall event frequency and 30\% weight to satellite-derived flood frequency:

\begin{equation}
SFHI_i = 100\left(0.7R_i+0.3F_i\right)
\label{eq:sfhi}
\end{equation}

\noindent where $R_i$ represents normalised extreme-rainfall event
frequency and $F_i$ represents min--max-normalised
Sentinel-1-derived flood frequency. The weighted formulation
assigns greater emphasis to extreme-rainfall exposure while
incorporating satellite-derived flood evidence as a
complementary indicator.

Although the SFHI has a theoretical range of 0–100, the maximum observed value was 38. Schools were classified into five ordered flood-hazard categories using empirical quintiles derived from the combined Punjab–Sindh SFHI distribution. The resulting categories represent very high, high, moderate, low and very low relative flood-related hazard rather than absolute inundation probabilities.

A province-specific sensitivity assessment indicated that recalculating the index using Punjab schools alone resulted in a change in flood-hazard classification for 56\% of Punjab schools, demonstrating the sensitivity of relative hazard classifications to the geographical reference population.

\begin{figure}[htbp]
\centering
\includegraphics[width=\textwidth]
{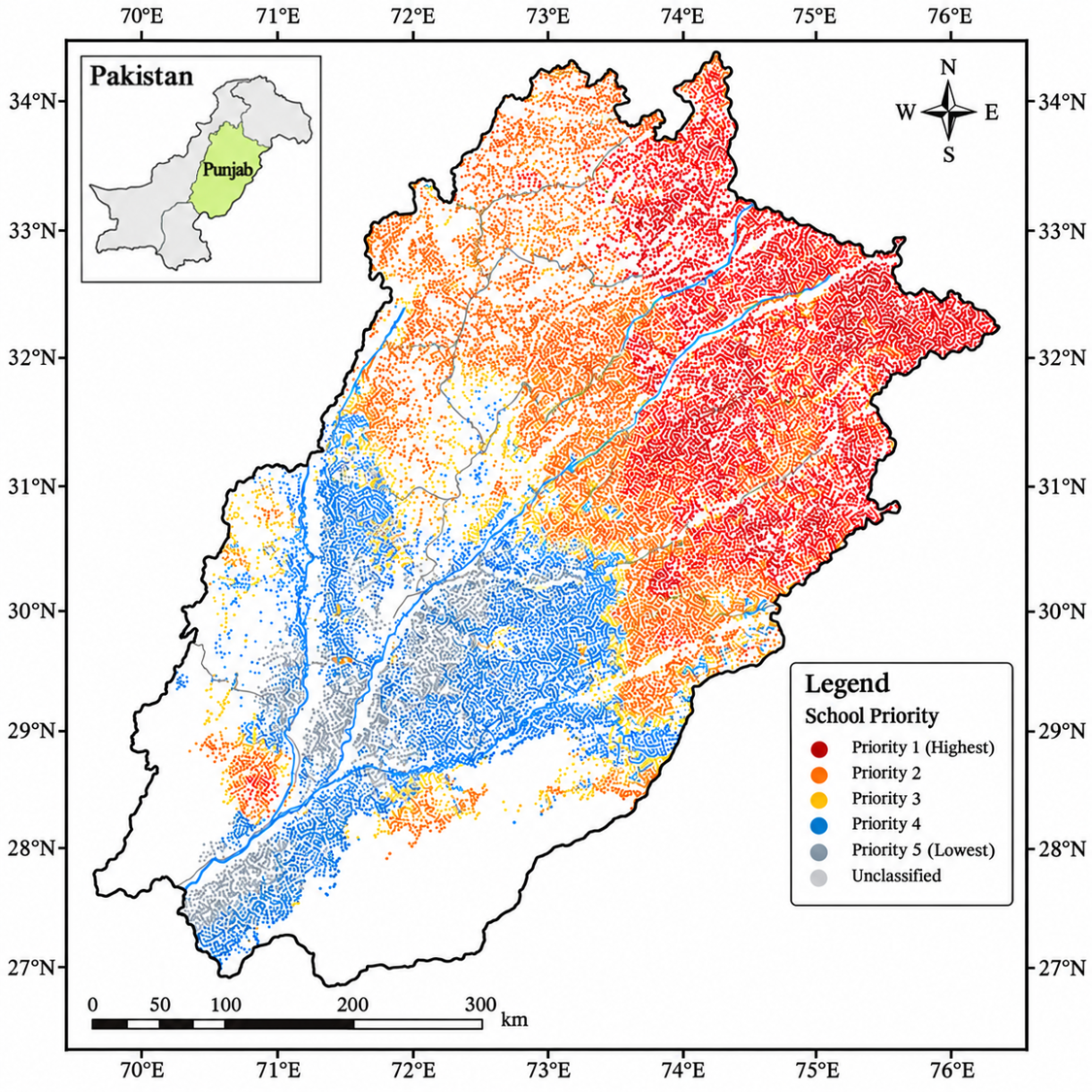}
\caption{Spatial distribution of school-level flood
hazard priorities derived from the SFHI across public
schools in Punjab, Pakistan.}
\label{fig:flood_priority}
\end{figure}

The application of the SFHI revealed
substantial spatial variation in flood-related
conditions across public schools in Punjab
(Fig.~\ref{fig:flood_priority}). Higher index
categories were geographically concentrated
across parts of northern and northeastern Punjab,
while lower categories were more prevalent
across several central and southern areas.

The spatial distribution of the SFHI across Punjab was predominantly driven by extreme-rainfall event frequency, as positive satellite-derived flood signals were identified at only 21 school locations. For schools with a valid zero satellite flood count, the index was determined exclusively by its rainfall component. Consequently, the SFHI provides a rainfall-dominated screening measure supplemented by satellite-derived surface-water evidence where detected. The absence of a positive satellite signal should not, however, be interpreted as confirmation of the absence of flooding.

\subsection{Smog Exposure and School Vulnerability}
\label{subsec:smog_results}

\subsubsection{CSI and Exposure Assessment}
\label{subsec:smog_method}

Wintertime atmospheric pollution was characterised using
a satellite-derived CSI, adapted
from the multi-sensor PCA-based framework developed by
\citet{JavedIGARSS2026}. The framework was extended
from its original application to provincial-scale
pollution assessment and school-level vulnerability
mapping across Punjab, Pakistan.

Five complementary atmospheric indicators were
incorporated: AOD from MODIS
MAIAC, and tropospheric NO$_2$,
SO$_2$, CO and
ultraviolet AI from Sentinel-5P
TROPOMI. These variables represent aerosol loading,
atmospheric trace-gas composition and absorbing
aerosol characteristics \citep{Lyapustin2018,Veefkind2012}.
The analysis covered four winter seasons
(November--February, 2021--2025). Quality-screened
observations were aggregated into monthly means
and harmonised to a common approximately 5-km
analytical grid. This harmonisation established
a common spatial support without implying an
improvement in the native resolution of the
source products, particularly for CO. Invalid
retrievals were excluded rather than assigned
zero values.

The five indicators were standardised and subjected
to PCA to derive data-driven weights from their
shared variability. The first principal component
was evaluated in terms of explained variance and
loading coherence. Where a coherent pollution-loading
component was identified, its absolute loadings were
normalised to obtain the indicator weights:

\begin{equation}
w_j =
\frac{|l_{j1}|}
{\sum_{j=1}^{5}|l_{j1}|},
\qquad
\sum_{j=1}^{5}w_j=1,
\label{eq:csi_weights}
\end{equation}

\noindent where $l_{j1}$ denotes the loading of indicator
$j$ on the first principal component. The CSI
was subsequently calculated as:

\begin{equation}
CSI_{g,t} =
\sum_{j=1}^{5}w_j Z_{g,t,j},
\label{eq:smog_csi}
\end{equation}

\noindent where $Z_{g,t,j}$ represents the standardised
value of indicator $j$ at grid cell $g$ during
month $t$. The component orientation was checked
to ensure that higher CSI values consistently
represented greater atmospheric pollution loading.
PCA-based weighting and aggregation follow
established composite-indicator construction
principles \citep{oecd2008}.

Monthly CSI values were aggregated into winter-season
means, followed by a four-season mean to characterise
persistent spatial pollution patterns. The resulting
provincial distribution was classified into low,
moderate and high relative exposure using the
33rd and 67th percentiles. These categories
represent relative atmospheric pollution loading
rather than regulatory air-quality thresholds
or measured ground-level pollutant concentrations.

School-level CSI values were extracted using
georeferenced public-school locations and their
corresponding grid cells. The satellite-derived
CSI revealed pronounced spatial heterogeneity in
wintertime atmospheric pollution exposure across
Punjab, providing the basis for geographically
differentiated school-level vulnerability assessment.

\subsubsection{Institutional Susceptibility and Vulnerability Prioritisation}

Institutional susceptibility was independently
assessed using PMIU indicators covering building
condition, functional-classroom availability and
student-to-classroom ratios. These variables
represented infrastructure condition and classroom
occupancy pressure, rather than direct measurements
of indoor air quality or ventilation.

Environmental exposure and institutional
susceptibility were combined through a five-category
priority classification. High-exposure schools
were assigned P1, P2 or P3 according to weak,
partial or adequate institutional conditions,
respectively. Under moderate or low exposure,
schools with weak or partial conditions were
assigned P4, while those with adequate conditions
were assigned P5. Schools lacking essential
institutional information remained unclassified.
The resulting classification provided a relative
assessment of school vulnerability to wintertime
atmospheric pollution.

\begin{figure}[htbp]
\centering
\includegraphics[width=\textwidth]
{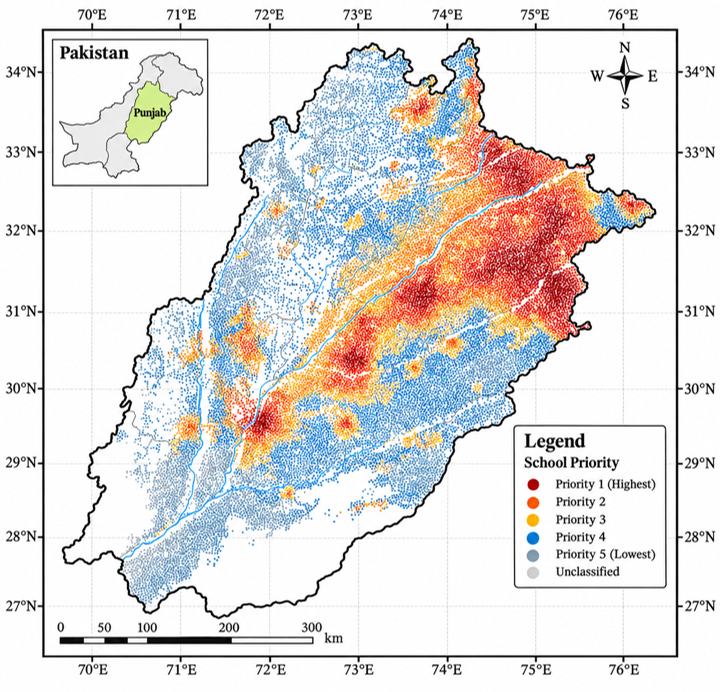}
\caption{Spatial distribution of smog-related school
vulnerability priorities derived from the
CSI across public schools in Punjab, Pakistan.}
\label{fig:smog_priority}
\end{figure}

The spatial distribution of school vulnerability
priorities (Fig.~\ref{fig:smog_priority}) showed
concentrations of higher priorities across
northeastern and parts of central Punjab,
contrasting with comparatively lower priorities
across substantial western and southern areas. The spatial distribution of P1 and P2 schools
indicates that elevated relative atmospheric
pollution exposure coincided with institutional
conditions associated with greater susceptibility.
Conversely, schools experiencing lower relative
exposure and comparatively adequate infrastructure
conditions were predominantly assigned lower
priority categories.

The geographical concentration of higher
priorities highlights the importance of
differentiating school-level intervention
requirements within the provincial pollution
landscape. These classifications represent
relative satellite-derived atmospheric pollution
exposure and institutional susceptibility, rather
than measured ground-level pollutant concentrations
or individual student exposure.

\begin{figure}[htbp]
    \centering
    \includegraphics[width=\textwidth]
    {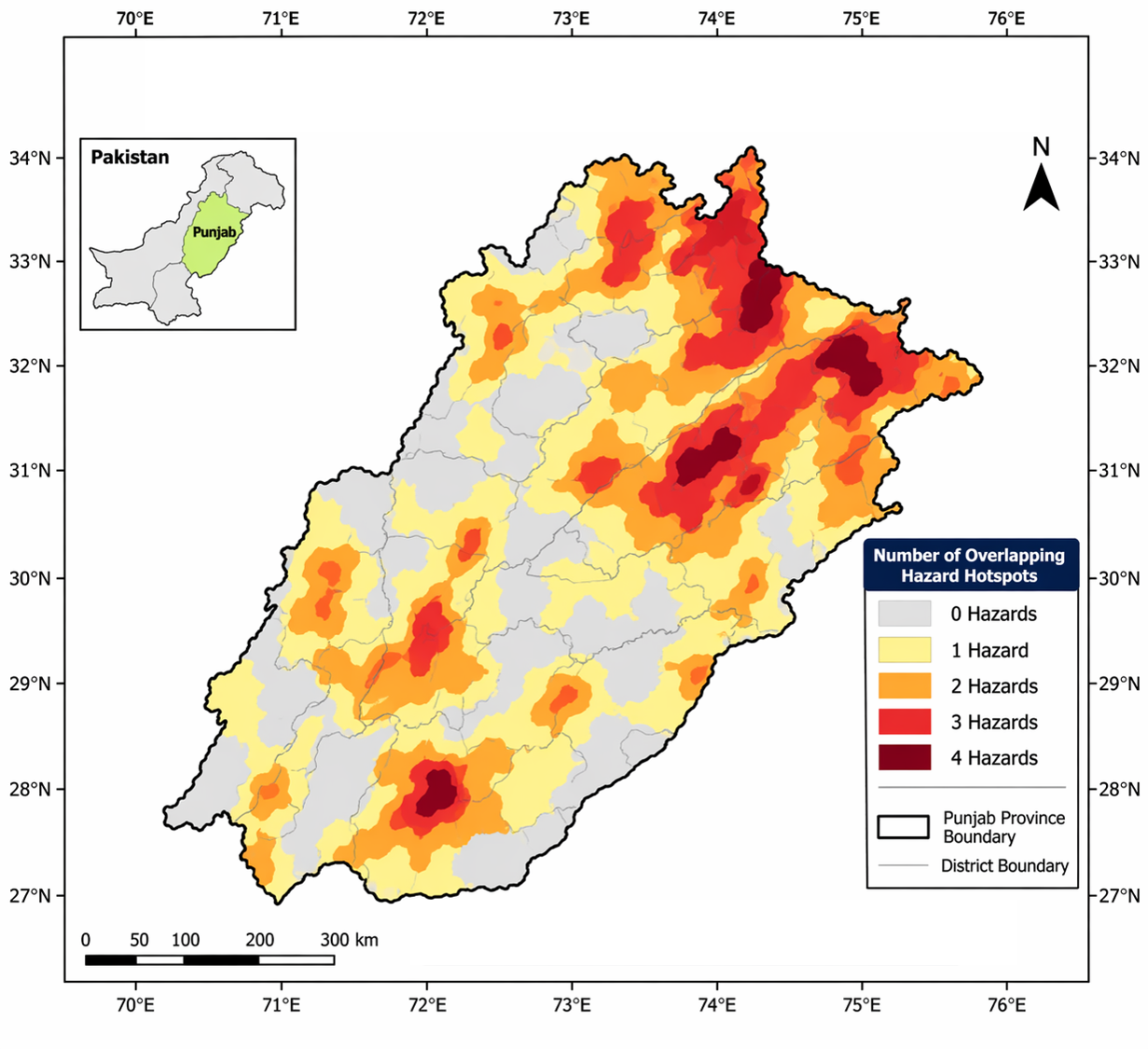}
    \caption{Spatial convergence of environmental exposure
hotspots across Punjab, Pakistan. The map depicts the
spatial overlap of statistically significant heatwave,
extreme-rainfall, flood and smog exposure hotspots
identified using the Getis--Ord $G_i^*$ statistic at the
95\% confidence level. Colours represent overlap across
zero to four hazard pathways, independently of school-level
institutional vulnerability.}
    \label{fig:multihazard_hotspots}
\end{figure}

\subsection{District-level Comparison of Hazard Exposure}
\label{subsec:district_results}

To examine geographical differences in hazard-specific
exposure, school-level heatwave and extreme-rainfall
indicators were aggregated at the district level.
Table~\ref{tab:district_exposure} presents the ten
districts with the highest mean cumulative exposure
for each hazard. The district rankings demonstrate both geographical
overlap and divergence in the distribution of
meteorological extremes. Seven districts appeared
among the ten highest-exposure districts for both
hazards: Gujrat, Hafizabad, Mandi Bahauddin,
Gujranwala, Sialkot, Sheikhupura and Jhelum.
However, their relative positions differed across
the two assessments.

\begin{table}[htbp]
\centering
\caption{Districts with the highest mean cumulative heatwave exposure (2021–June 2026) and extreme-rainfall exposure (2021–2025).}
\label{tab:district_exposure}
\small
\begin{tabular}{rlrlr}
\toprule
Rank & Heatwave district & Days &
Rainfall district & Days \\
\midrule
1 & Gujrat & 41 & Narowal & 22 \\
2 & Hafizabad & 41 & Lahore & 22 \\
3 & Mandi Bahauddin & 41 & Sialkot & 22 \\
4 & Khanewal & 40 & Gujrat & 21 \\
5 & Gujranwala & 40 & Sheikhupura & 20 \\
6 & Sialkot & 40 & Jhelum & 20 \\
7 & Sheikhupura & 40 & Hafizabad & 20 \\
8 & Jhelum & 39 & Gujranwala & 19 \\
9 & Toba Tek Singh & 39 & Mandi Bahauddin & 19 \\
10 & Layyah & 39 & Kasur & 19 \\
\bottomrule
\end{tabular}
\end{table}

Narowal, Lahore and Kasur appeared exclusively
among the ten highest rainfall-exposure districts,
whereas Khanewal, Toba Tek Singh and Layyah
appeared exclusively among the ten highest
heatwave-exposure districts. These contrasting
patterns demonstrate the importance of retaining
hazard-specific exposure assessments when
identifying geographical intervention requirements.

The district-level distributions of heatwave
vulnerability, rainfall vulnerability, flood hazard
and smog vulnerability provide complementary
perspectives on school-level intervention
requirements. Their classifications retain distinct
measurement bases and interpretations. Consequently,
district-level priority counts and associated
enrolment are interpreted within their respective
assessment pathways rather than as directly
equivalent measures of vulnerability. These geographical similarities and differences
provide the basis for examining cross-hazard
priority patterns and combined intervention
requirements.

\subsection{Cross-hazard Assessment and Intervention Priorities}
\label{sec:combined_vulnerability}

\subsubsection{Cross-hazard Priority Assessment}

The application of the proposed framework produced
four distinct school-level assessment outputs:
heatwave vulnerability, extreme-rainfall vulnerability,
flood-hazard screening and smog vulnerability.
Each classification was derived using its respective
hazard-specific indicators and assessment procedures.

The resulting priorities were compared at school
and district levels to identify geographical
concentrations and potential overlaps in intervention
requirements. Schools classified as P1 or P2 under multiple assessments were
identified as overlapping high-priority locations. The individual
hazard-specific classifications were retained to preserve their
distinct analytical interpretations. For consolidated intervention
planning, a cumulative priority classification was subsequently
derived using a most-severe-priority rule across the four assessment
pathways, rather than aggregating the underlying environmental
indicators into a single composite hazard score. District-level distributions were subsequently
compiled to examine the spatial concentration of
school priorities across Punjab. 

To examine the spatial convergence of environmental exposure,
hazard-specific hotspot analyses were conducted independently
for extreme heat, extreme rainfall, flooding and wintertime
atmospheric pollution using the Getis--Ord $G_i^*$ statistic.
The analysis was performed at the grid-cell level using
hazard-specific environmental exposure and occurrence
indicators, without incorporating school locations,
institutional susceptibility or coping-capacity variables.
Statistically significant hotspots were identified at the
95\% confidence level ($p < 0.05$), without adjustment for
multiple testing.

The resulting hotspot layers were spatially overlaid to
identify grid cells exhibiting significant exposure clustering
across zero, one, two, three or four hazard pathways
(Fig.~\ref{fig:multihazard_hotspots}). This analysis
characterises the geographical co-occurrence of environmental
exposure hotspots independently of school-level vulnerability
classifications. Consequently, areas exhibiting overlapping
environmental exposure hotspots do not necessarily correspond
to concentrations of schools assigned higher intervention
priorities.

\subsubsection{Cumulative Multi-Hazard Vulnerability and District-Level Intervention Priorities}
\label{subsec:cumulative_multihazard}

The cumulative classification adopted a most-severe-priority
rule, whereby each school retained the highest intervention
priority assigned across the four assessment pathways. Given
the ordinal representation of priority categories, with P1
denoting the highest priority and P5 the lowest, the cumulative
priority for school $i$ was determined as:

\begin{equation}
P_i^{\mathrm{cum}} =
\min \left(
P_i^{\mathrm{H}},
P_i^{\mathrm{R}},
P_i^{\mathrm{F}},
P_i^{\mathrm{S}}
\right),
\label{eq:cumulative_priority}
\end{equation}

\noindent where $P_i^{\mathrm{H}}$, $P_i^{\mathrm{R}}$,
$P_i^{\mathrm{F}}$ and $P_i^{\mathrm{S}}$ denote the
heatwave, extreme-rainfall, flood and smog priority
classifications, respectively.

This non-compensatory decision rule ensures that a high
intervention priority identified under one assessment pathway
is not offset by lower priorities under other pathways.
The resulting classification represents a consolidated
intervention priority rather than a composite measure of
physical hazard intensity or absolute multi-hazard risk.

At the provincial level, 125 schools (0.24\%) were assigned to Priority 1 (P1), while 9,425 schools (18.06\%) were assigned to Priority 2 (P2). Collectively, these categories comprised 9,550 high-priority schools, representing 18.30\% of the provincial school inventory. Priority 3 (P3) accounted for 10,217 schools (19.57\%), while Priority 4 (P4) and Priority 5 (P5) comprised 14,993 (28.72\%) and 12,908 (24.73\%) schools, respectively. The remaining 4,528 schools (8.67\%) remained unclassified owing to missing institutional information.

High-priority institutions exhibited pronounced
geographical concentration across northern and
northeastern Punjab. Sialkot recorded the largest
number of P1--P2 schools (1,285), followed by
Gujranwala (1,013), Gujrat (906), Rawalpindi (896)
and Lahore (799). Collectively, these five districts
accounted for 4,899 schools, representing 51.30\%
of all high-priority institutions across Punjab.
Within the highest intervention category (P1),
Gujranwala and Gujrat each contained 18 schools,
followed by Sialkot (15), Sheikhupura (10) and
Kasur (10). These five districts accounted for
56.80\% of all P1 institutions.

The proportional distribution of high-priority
schools revealed a complementary geographical
pattern. Lahore recorded the highest proportion
of P1--P2 schools relative to its total school
inventory (65.65\%), followed by Sialkot (65.23\%),
Gujrat (61.76\%), Gujranwala (60.48\%) and
Narowal (53.63\%). In contrast, Bahawalpur,
Rahim Yar Khan, Bhakkar and Lodhran contained
no schools classified within P1 or P2. These
differences demonstrate geographical variation
in cumulative intervention priorities and highlight
the importance of considering both absolute
institutional counts and relative concentrations
when allocating adaptation resources.

A total of 4,528 schools remained unclassified owing to missing PMIU institutional capacity information. Although flood-related hazard conditions could be characterised using the SFHI, this hazard-only index did not independently provide sufficient information for institutional vulnerability prioritisation. The geographical distribution of unclassified schools highlights spatial differences in the completeness of administrative infrastructure records. The district-wise distribution of schools across
the five cumulative priority categories is presented
in Table~\ref{tab:combined_vulnerability}.

\begin{table*}[htbp]
\centering
\caption{District-wise distribution of public schools
across cumulative multi-hazard vulnerability priority
categories in Punjab, Pakistan.}
\label{tab:combined_vulnerability}

\scriptsize
\setlength{\tabcolsep}{4pt}
\renewcommand{\arraystretch}{1.12}

\begin{tabular*}{\textwidth}
{@{\extracolsep{\fill}}lrrrrrrrr@{}}

\toprule
\textbf{District} &
\textbf{P1} &
\textbf{P2} &
\textbf{P3} &
\textbf{P4} &
\textbf{P5} &
\textbf{UC} &
\textbf{Total} &
\textbf{P1--P2} \\
\midrule

Sialkot          & 15 & 1,270 & 345 & 7    & 146  & 187 & 1,970 & 1,285 \\
Gujranwala       & 18 & 995   & 436 & 7    & 93   & 126 & 1,675 & 1,013 \\
Gujrat           & 18 & 888   & 385 & 0    & 96   & 80  & 1,467 & 906 \\
Rawalpindi       & 3  & 893   & 611 & 4    & 183  & 128 & 1,822 & 896 \\
Lahore           & 6  & 793   & 231 & 1    & 87   & 99  & 1,217 & 799 \\
Narowal          & 6  & 681   & 311 & 19   & 79   & 185 & 1,281 & 687 \\
Sheikhupura      & 10 & 626   & 400 & 2    & 118  & 262 & 1,418 & 636 \\
Kasur            & 10 & 459   & 265 & 387  & 230  & 139 & 1,490 & 469 \\
Faisalabad       & 6  & 427   & 490 & 852  & 431  & 112 & 2,318 & 433 \\
Chakwal          & 2  & 418   & 178 & 386  & 149  & 67  & 1,200 & 420 \\
Jhelum           & 4  & 405   & 295 & 20   & 54   & 49  & 827   & 409 \\
Mandi Bahauddin  & 6  & 298   & 415 & 0    & 57   & 67  & 843   & 304 \\
Sargodha         & 4  & 237   & 105 & 1,184& 387  & 95  & 2,012 & 241 \\
Okara            & 4  & 235   & 96  & 745  & 318  & 170 & 1,568 & 239 \\
Attock           & 2  & 185   & 303 & 211  & 487  & 94  & 1,282 & 187 \\
Nankana Sahib    & 1  & 160   & 219 & 147  & 220  & 53  & 800   & 161 \\
Chiniot          & 7  & 134   & 28  & 363  & 127  & 43  & 702   & 141 \\
Hafizabad        & 1  & 129   & 535 & 3    & 64   & 69  & 801   & 130 \\
Sahiwal          & 1  & 51    & 173 & 368  & 564  & 47  & 1,204 & 52 \\
Rajanpur         & 1  & 27    & 49  & 348  & 502  & 222 & 1,149 & 28 \\
Mianwali         & 0  & 31    & 25  & 743  & 423  & 74  & 1,296 & 31 \\
Jhang            & 0  & 16    & 708 & 396  & 351  & 163 & 1,634 & 16 \\
Toba Tek Singh   & 0  & 16    & 432 & 466  & 263  & 31  & 1,208 & 16 \\
Khushab          & 0  & 12    & 11  & 581  & 346  & 50  & 1,000 & 12 \\
Muzaffargarh     & 0  & 12    & 578 & 448  & 707  & 346 & 2,091 & 12 \\
Multan           & 0  & 9     & 581 & 243  & 468  & 137 & 1,438 & 9 \\
Khanewal         & 0  & 6     & 756 & 175  & 303  & 68  & 1,308 & 6 \\
Layyah           & 0  & 5     & 622 & 440  & 435  & 109 & 1,611 & 5 \\
Dera Ghazi Khan  & 0  & 4     & 403 & 447  & 717  & 123 & 1,694 & 4 \\
Pakpattan        & 0  & 1     & 0   & 642  & 202  & 58  & 903   & 1 \\
Bahawalnagar     & 0  & 1     & 75  & 1,166& 853  & 215 & 2,310 & 1 \\
Vehari           & 0  & 1     & 140 & 598  & 685  & 86  & 1,510 & 1 \\
Bahawalpur       & 0  & 0     & 2   & 884  & 759  & 305 & 1,950 & 0 \\
Rahim Yar Khan   & 0  & 0     & 0   & 1,492& 1,224& 307 & 3,023 & 0 \\
Bhakkar          & 0  & 0     & 1   & 701  & 556  & 81  & 1,339 & 0 \\
Lodhran          & 0  & 0     & 13  & 517  & 224  & 81  & 835   & 0 \\

\midrule
\textbf{Punjab total}
& \textbf{125}
& \textbf{9,425}
& \textbf{10,217}
& \textbf{14,993}
& \textbf{12,908}
& \textbf{4,528}
& \textbf{52,196}
& \textbf{9,550} \\

\bottomrule
\end{tabular*}

\vspace{2mm}

\begin{minipage}{\textwidth}
\footnotesize
\textit{Note:} P1 represents the highest intervention
priority and P5 the lowest. UC denotes schools unclassified owing to missing required PMIU institutional capacity information. P1--P2 represents the combined number of
high-priority schools. Districts are ordered by
descending P1--P2 school counts.
\end{minipage}

\end{table*}

Overall, the cumulative assessment distinguishes
districts with substantial absolute intervention
burdens from those with high proportional
concentrations of priority schools. While Sialkot
exhibited the largest absolute number of high-priority
institutions, Lahore exhibited the highest relative
concentration. These complementary measures provide
a spatially differentiated basis for infrastructure
assessment, resource allocation and climate adaptation
planning across Punjab's public education system.

\subsection{External Corroboration of Assessed Hazards}
\label{sec:external_corroboration_results}

Comparison with official meteorological, disaster management
and environmental records provided external evidence supporting
the occurrence and geographical relevance of the assessed
environmental hazards
(Table~\ref{tab:external_corroboration}). Several identified heatwave episodes exhibited temporal
correspondence with official meteorological observations.
During the longest identified regional event, extending from
15 May to 3 June 2024, PMD recorded a maximum temperature
of 52.5~$^{\circ}$C at Mohenjo-Daro on 26 May
\citep{pmdMay2024}. The identified event of 14--17 April
2025 also coincided with documented extreme-temperature
conditions across southern Punjab and Sindh, including a
maximum temperature of 49~$^{\circ}$C at Shaheed Benazirabad
on 17 April \citep{pmdApril2025}. Additional evidence was
provided by the maximum temperature of 50.5~$^{\circ}$C
recorded at Jacobabad on 13 June 2025, corresponding
temporally with the identified episode of 8--13 June
\citep{pmdJune2025}.

Extreme-rainfall events similarly exhibited correspondence
with documented precipitation episodes. The identified event
of 6--11 September 2021 coincided with a daily rainfall
observation of 169~mm at PAF Nur Khan on 8 September
\citep{pmdSeptember2021}. Several events identified during
July and August 2022 overlapped with prolonged rainfall
spells documented by PMD, during which Punjab experienced
monthly rainfall departures of +116\% and +52\%,
respectively \citep{pmdMonsoon2022}. The identified event
of 18--24 July 2023 was further supported by an observed
daily rainfall of 206~mm in Lahore on 23 July
\citep{pmdJuly2023}.

Flood-related conditions were corroborated at the regional
scale through UNOSAT assessments documenting inundation
in Punjab during the 2022 and 2025 monsoon seasons
\citep{unosat2022,unosat2025SAR}. Complementary Sentinel-2
observations during July 2025 provided additional
cross-sensor evidence of surface-water occurrence
\citep{unosat2025Optical1,unosat2025Optical2}.

The educational relevance of wintertime atmospheric pollution
was supported by official records concerning restrictions
on educational activities during the 2023--2024 and
2024--2025 winter seasons. In particular, EPA Punjab issued
school closure and online-learning directives during the
November 2024 smog emergency, alongside environmental
restrictions in Lahore, Faisalabad, Gujranwala and Multan
\citep{epaSOE2025,epaSchools2024,epaRestrictions2024}.

\begin{table}[htbp]
\centering
\caption{External corroboration of identified environmental
hazards using official meteorological, disaster management
and environmental records.}
\label{tab:external_corroboration}
\footnotesize
\setlength{\tabcolsep}{4pt}
\renewcommand{\arraystretch}{1.25}

\begin{tabularx}{\textwidth}{
p{1.35cm}
p{2.05cm}
X
p{1.65cm}
p{1.8cm}}
\toprule

\textbf{Hazard} &
\textbf{Identified period} &
\textbf{Official documented evidence} &
\textbf{Correspondence} &
\textbf{Source} \\

\midrule

Heatwave &
15 May--3 June 2024 &
Maximum temperature of 52.5~$^{\circ}$C recorded at
Mohenjo-Daro on 26 May. &
Temporal and regional &
\citep{pmdMay2024} \\

Heatwave &
14--17 April 2025 &
Extreme-temperature conditions across southern Punjab
and Sindh, including 49~$^{\circ}$C at Shaheed Benazirabad
on 17 April. &
Temporal and regional &
\citep{pmdApril2025} \\

Heatwave &
8--13 June 2025 &
Maximum temperature of 50.5~$^{\circ}$C recorded at
Jacobabad on 13 June. &
Temporal &
\citep{pmdJune2025} \\

\midrule

Extreme rainfall &
6--11 September 2021 &
Daily rainfall of 169~mm recorded at PAF Nur Khan
on 8 September. &
Temporal and regional &
\citep{pmdSeptember2021} \\

Extreme rainfall &
July 2022 events &
Major rainfall spells during 4--12, 14--18 and
21--31 July; Punjab rainfall departure of +116\%. &
Temporal and regional &
\citep{pmdMonsoon2022} \\

Extreme rainfall &
August 2022 events &
Persistent heavy rainfall during 11--27 August;
Punjab rainfall departure of +52\%. &
Temporal and regional &
\citep{pmdMonsoon2022} \\

Extreme rainfall &
18--24 July 2023 &
Daily rainfall of 206~mm recorded in Lahore
on 23 July. &
Temporal and regional &
\citep{pmdJuly2023} \\

Extreme rainfall &
14--24 July 2025 &
Official rainfall reports and heavy-rainfall advisory
covering parts of the identified event window. &
Contextual &
\citep{pdmaRainfall2025} \\

\midrule

Flooding &
2022 monsoon &
Satellite-derived assessments documenting floodwater
occurrence and subsequent recession in Punjab. &
Regional &
\citep{unosat2022} \\

Flooding &
July 2025 &
Sentinel-1-derived flood extent mapped across
Punjab on 10 July. &
Regional &
\citep{unosat2025SAR} \\

Flooding &
July 2025 &
Complementary Sentinel-2 surface-water observations
on 11 and 31 July. &
Cross-sensor contextual &
\citep{unosat2025Optical1,unosat2025Optical2} \\

\midrule

Smog &
Winter 2023--2024 &
Officially documented court directions concerning
Saturday closures of educational institutions
through January 2024. &
Seasonal and educational &
\citep{epaSOE2025} \\

Smog &
Winter 2024--2025 &
School closure and online-learning directives
during the November 2024 smog emergency, alongside
restrictions in major Punjab districts. &
Seasonal, regional
and educational &
\citep{epaSchools2024,epaRestrictions2024} \\

\bottomrule
\end{tabularx}

\vspace{2mm}

\begin{minipage}{\textwidth}
\footnotesize
\textit{Note:} The table presents documented examples of
external correspondence. Temporal agreement indicates
overlap with an identified event window, whereas regional
agreement indicates occurrence within the relevant
geographical domain. Neither establishes exact spatial
footprint agreement or school-level exposure accuracy.
Contextual evidence includes broader seasonal observations
and official advisories. Unlisted events should not be
interpreted as absent or incorrectly identified.
\end{minipage}

\end{table}

Collectively, the official records support the occurrence
and broader geographical relevance of the assessed
environmental hazards. The strength of correspondence
varied according to the temporal and geographical specificity
of the available documentation. Accordingly, these findings
provide external corroboration of environmental hazard
occurrence rather than quantitative validation of school-level
exposure estimates, institutional vulnerability classifications
or realised educational impacts.

\section{Discussion}
\label{sec:discussion}

\subsection{From Hazard Exposure to Institutional Vulnerability}

The findings demonstrate that the geographical distribution of 
environmental hazards does not necessarily correspond to the 
distribution of institutional intervention requirements. While 
regional climate and atmospheric conditions establish the broader 
exposure context, differences in school infrastructure and 
essential services differentiate vulnerability among individual 
institutions. This distinction is fundamental to the proposed 
framework, which considers environmental exposure alongside 
institutional conditions that may influence the capacity to 
maintain safe and functional learning environments.

This interpretation is consistent with the broader conceptual 
understanding of climate vulnerability, in which exposure and 
pre-existing institutional and social conditions jointly shape 
the consequences of environmental stressors. 
\citet{prentice2024} identify multiple pathways through which 
climate-related hazards can affect educational outcomes, 
emphasising that existing vulnerabilities moderate these 
relationships. The proposed framework operationalises this 
perspective spatially by integrating environmental observations 
with administrative records at individual school locations.

The contrasting geographical patterns of heatwave and 
extreme-rainfall exposure further demonstrate the limitations 
of relying on a single hazard indicator or aggregate district 
ranking. District-level assessments may obscure differences 
among institutions operating within similar climatic and 
administrative contexts. By adopting the individual school 
as the unit of assessment, the framework enables a more 
spatially differentiated identification of intervention 
requirements.

The resulting priority classifications should nevertheless 
be interpreted as decision-support categories rather than 
deterministic measures of realised loss. Higher priority 
indicates a combination of environmental exposure and 
institutional conditions warranting further attention, 
rather than confirmed educational disruption or anticipated 
damage. The broader contribution of the framework therefore 
lies in translating heterogeneous environmental and 
administrative observations into institution-level 
priorities, an approach that is potentially transferable 
to other education systems with comparable georeferenced 
records.

\subsection{Implications of Meteorological Extremes for Educational Continuity}

The heatwave assessment highlights the importance of 
considering institutional coping capacity alongside 
recurrent exposure to extreme temperatures. Electricity 
and drinking-water provision represent operationally 
relevant dimensions of school preparedness, as the 
functionality of essential services may influence the 
ability of institutions to maintain suitable learning 
environments during periods of elevated thermal stress.

The broader literature establishes that climate stressors 
can affect educational participation and performance 
through interacting physiological, infrastructural and 
socioeconomic pathways \citep{prentice2024}. However, 
the present assessment does not directly measure classroom 
temperature, thermal comfort, heat-related illness or 
learning outcomes. Heatwave priorities should therefore 
be interpreted as indicators of institutional vulnerability 
under elevated temperature exposure rather than empirical 
estimates of heat-induced educational losses.

The extreme-rainfall assessment similarly demonstrates 
that event occurrence alone provides an incomplete 
representation of institutional exposure. The five largest 
identified events exposed approximately 22,790--27,610 
schools, with corresponding enrolled populations ranging 
from 5.48 to 6.73 million. Notably, the event exposing 
the largest number of schools did not correspond to the 
largest enrolled population. This distinction highlights 
the importance of considering both institutional counts 
and associated enrolment when assessing potential 
intervention burdens.

Rainfall-related vulnerability additionally reflects building condition, learning-space continuity, sanitation and drinking-water provision. These dimensions represent complementary infrastructure and essential-service characteristics that may influence educational continuity during extreme precipitation events. Evidence 
from the 2022 Pakistan floods illustrates the relevance 
of these institutional mechanisms. \citet{gul2024} 
documented school damage, interruptions to academic 
activities and inadequate water and sanitation facilities 
in affected communities of Nowshera. Similarly, Pakistan's 
Post-Disaster Needs Assessment documented extensive damage 
to educational infrastructure following the 2022 floods 
\citep{WorldBank2022PDNA}. Although these observations 
do not independently validate the classifications generated 
for Punjab's schools, they establish the wider relevance 
of infrastructure condition and essential services to 
educational continuity.

Taken together, the heatwave and rainfall assessments 
indicate that institutional preparedness cannot be 
inferred from environmental exposure alone. Schools 
experiencing comparable external conditions may require 
different interventions depending on the functionality 
of essential services and infrastructure. This supports 
differentiated adaptation strategies encompassing both 
preventive infrastructure improvements and operational 
preparedness.

\subsection{Interpretation of Satellite-derived Flood Hazard}

The SFHI extends the 
assessment beyond precipitation extremes by incorporating 
remotely observed evidence of surface-water occurrence. 
The integration of CHIRPS-derived rainfall exposure and 
Sentinel-1-derived flood frequency provides a complementary 
spatial screening perspective, particularly in monsoon 
environments where persistent cloud cover can constrain 
optical satellite observations.

The applicability of this approach in Pakistan is 
supported by \citet{roth2023}, who demonstrated the 
utility of Sentinel-1 observations in documenting the 
spatial evolution of the 2022 floods. Their analysis 
illustrates the potential of multi-temporal SAR 
observations for large-area flood monitoring, particularly 
where conventional field-based information is limited. 
The proposed framework extends this observational 
approach to an institution-centred assessment by linking 
surface-water evidence with georeferenced school locations 
and precipitation-derived exposure.

However, the SFHI should be interpreted within the 
limitations of its constituent observations. Sentinel-1 
acquisitions provide temporally discrete observations 
and may not capture short-lived inundation occurring 
between satellite overpasses. Detection can also be 
affected by vegetation, urban structures, radar geometry 
and surface characteristics \citep{roth2023}. Furthermore, 
rainfall exposure and observed surface-water frequency 
represent related aspects of hydrological hazard rather 
than entirely independent processes.

The weighted aggregation assigns greater emphasis to extreme-rainfall event frequency while incorporating satellite-derived flood evidence as a complementary indicator. Given the limited occurrence of positive satellite flood signals across Punjab schools, the resulting spatial pattern is predominantly rainfall-driven. The SFHI should therefore be interpreted as a relative flood-related hazard screening measure rather than a direct estimate of inundation probability, depth, duration or infrastructure damage.

Accordingly, the SFHI should be regarded as a relative 
flood-hazard screening measure rather than a comprehensive 
assessment of institutional flood vulnerability. Its 
application in infrastructure planning should be 
complemented by local drainage assessments, flood-history 
verification and site-level inspections.

\subsection{Atmospheric Pollution and School Vulnerability}

An important extension of the proposed framework is 
the inclusion of wintertime atmospheric pollution 
alongside meteorological and hydrological hazards. 
Unlike the heatwave and extreme-rainfall assessments, 
which characterise episodic environmental extremes, 
the smog assessment examines persistent spatial patterns 
of relative atmospheric pollution loading across 
multiple winter seasons. This introduces an additional 
environmental stressor relevant to educational 
institutions, particularly in regions experiencing 
recurrent seasonal pollution.

The use of complementary satellite observations is 
supported by regional aerosol research. 
\citet{Liaqut2023} identified the prevalence of 
biomass-burning and urban-industrial aerosol 
characteristics during the smog season at Lahore 
and other South Asian monitoring locations. Similarly, 
\citet{zeb2024} documented substantial seasonal 
variability in aerosol optical properties over Lahore, 
including the prominence of absorbing urban-industrial 
and biomass-burning aerosols during winter. These 
findings provide regional scientific context for the 
integration of aerosol and atmospheric-composition 
indicators in characterising wintertime pollution 
patterns.

The CSI provides a multi-indicator 
representation of relative atmospheric pollution 
loading, while the integration of building condition, 
classroom functionality and occupancy pressure 
introduces an institutional dimension to the assessment. 
This distinction enables the identification of schools 
where elevated relative pollution exposure coincides 
with conditions associated with greater institutional 
susceptibility.

Nevertheless, satellite-derived atmospheric indicators 
require careful interpretation. AOD represents 
column-integrated aerosol extinction, while satellite 
trace-gas products represent atmospheric column or 
vertically integrated quantities. Their relationship 
with near-surface pollutant concentrations depends 
on atmospheric vertical structure, boundary-layer 
conditions, aerosol properties and retrieval 
characteristics \citep{Holloway2025}. Consequently, 
the CSI should not be interpreted as a direct 
measurement of ground-level PM$_{2.5}$ concentration 
or individual student inhalation exposure.

The smog assessment also does not establish indoor 
pollution exposure or quantify associated health 
effects among students. Instead, it provides a 
spatial screening basis for identifying institutions 
warranting closer examination of classroom environments, 
building conditions and pollution-related preparedness. 
Its inclusion broadens the scope of school vulnerability 
assessment beyond conventional climate extremes to 
encompass an important dimension of environmental 
quality.

\subsection{Implications for Multi-hazard Education-sector Planning}

The four assessment pathways provide complementary 
information for climate- and environment-responsive 
education planning. Heatwave and extreme-rainfall 
priorities characterise institutional vulnerability 
to meteorological extremes, the SFHI identifies 
relative flood-related hazard conditions, and the 
smog assessment integrates relative wintertime 
atmospheric pollution exposure with institutional 
susceptibility. Their joint interpretation provides 
a broader understanding of the environmental pressures 
affecting educational infrastructure than any individual 
hazard assessment could offer.

However, the hazard-specific outputs should not be treated as
interchangeable measures of environmental risk, given differences
in their underlying observations, temporal structures and
measurement properties. The cumulative priority classification
addresses this distinction through a non-compensatory
most-severe-priority rule applied to the ordinal intervention
categories rather than through numerical aggregation of the
underlying environmental indicators. Furthermore, extreme
rainfall contributes to both the rainfall vulnerability pathway
and the SFHI, introducing conceptual dependence between these
assessments. Agreement between their spatial patterns should
therefore not automatically be interpreted as independent
confirmation of flood vulnerability. Retaining distinct
hazard-specific outputs alongside the cumulative classification
preserves their analytical meaning while supporting coordinated
intervention planning.

From an operational perspective, the framework 
supports a two-level planning approach. District-level 
summaries can guide the geographical allocation of 
inspection and adaptation resources, while school-level 
classifications can identify individual institutions 
requiring more detailed verification. Potential 
interventions include improvements to electricity 
and water provision, drainage, structural safety, 
sanitation and learning-space functionality, alongside 
pollution-aware school management and preparedness 
measures. These interventions are consistent with 
the broader emphasis on climate-resilient educational 
infrastructure and continuity planning reflected in 
disaster-recovery assessments 
\citep{WorldBank2022PDNA}.

The cumulative multi-hazard assessment further illustrates the
importance of distinguishing absolute intervention burdens from
proportional concentrations of institutional vulnerability. Across
the four assessment pathways, Sialkot contained the largest number
of high-priority schools, while Lahore exhibited the highest
proportion of schools classified within P1 and P2. The concentration
of more than half of the provincial high-priority school inventory
within five districts demonstrates the potential value of
geographically targeted infrastructure assessments. Nevertheless,
districts with relatively few high-priority institutions should not
be interpreted as free from environmental risk, particularly where
administrative information remains incomplete.

External corroboration using official meteorological, 
disaster management and environmental records reinforces 
the relevance of the selected environmental stressors 
to educational infrastructure planning. However, 
documentary correspondence establishes contextual 
support for hazard occurrence rather than independent 
validation of school-level vulnerability classifications 
or their predictive performance.

Beyond the Punjab application, the modular structure 
of the framework offers potential applicability to 
other geographical and institutional contexts. The 
integration of satellite-derived environmental 
observations with georeferenced administrative records 
provides a common analytical foundation, while 
hazard-specific indicators and institutional 
classification criteria can be adapted to reflect 
local environmental conditions, infrastructure 
characteristics and data availability. This flexibility 
is particularly relevant in data-constrained settings 
where comprehensive environmental monitoring and 
school-level impact records may be limited.

\subsection{Limitations and Directions for Further Research}

Several limitations qualify the interpretation and 
application of the findings. First, the school-location 
inventory and administrative infrastructure records 
originate from different reporting periods. Changes 
in school facilities, enrolment and service functionality 
may therefore not be fully captured. Drainage conditions 
were excluded from the institutional capacity assessment 
because corresponding administrative records were 
available for only 0.04\% of schools. Furthermore, 
school-level historical damage records were unavailable, 
limiting the assessment of realised infrastructure impacts.

Second, the spatial resolution of gridded environmental 
products limits the representation of school-level 
conditions. Extracted values characterise grid cells 
rather than individual school microenvironments, 
particularly in urban areas where environmental 
conditions may vary over short distances.

Third, the flood assessment is constrained by Sentinel-1 
acquisition frequency, surface-water detection 
characteristics and assumptions underlying the 
integration of rainfall and radar-derived indicators. 
Given that positive satellite-derived flood signals 
were identified at only 21 schools in Punjab, the SFHI 
predominantly reflects extreme-rainfall exposure. 
Flood-hazard classifications were also sensitive to 
the geographical reference population, with 56\% of 
Punjab schools changing hazard category when the index 
was recalculated using Punjab schools alone. Similarly, 
the smog assessment relies on satellite-derived 
observations without comprehensive ground-based 
validation. These indices therefore support relative 
spatial screening rather than direct estimation of 
inundation characteristics or surface-level pollutant 
concentrations.

Fourth, infrastructure classifications, exposure 
thresholds and composite-index weights represent 
modelling choices that may influence school priorities. 
Future research should assess the robustness of 
classifications under alternative weights, thresholds 
and classification criteria, consistent with established 
guidance for composite-indicator construction 
\citep{oecd2008}.

Fifth, incomplete administrative information limited 
the coverage of institutional vulnerability assessments. 
A total of 4,528 schools remained unclassified owing 
to missing PMIU institutional capacity information. 
Although environmental hazard indicators characterise 
environmental exposure, the absence of corresponding 
institutional information prevented vulnerability 
prioritisation for these schools. Future assessments 
would benefit from more complete and temporally 
consistent infrastructure records.

Sixth, external corroboration relies on documented 
hazard occurrences rather than systematic quantitative 
validation. Official records provide contextual support 
but do not establish the accuracy of individual 
school-level exposure estimates or priority classifications.

Seventh, the framework does not explicitly assess 
institutional and emergency preparedness. The 
effectiveness of resilience interventions may depend 
on the training and operational readiness of school 
staff and emergency response personnel. Future research 
should examine whether formal education systems and 
informal disaster preparedness initiatives provide 
adequate training and guidance to support the 
implementation of school-level climate resilience 
measures.

Finally, the study does not directly estimate school 
closures, attendance, enrolment changes, student health 
outcomes, infrastructure-repair costs or changes in 
educational attainment. The identified priorities should 
therefore be interpreted as screening outputs rather 
than validated predictions of realised impacts. Future 
research should strengthen empirical validation through 
school-level field inspections, historical damage records, 
observed school closures and independent environmental 
measurements, linking these to indicators of student 
access and attainment.

Despite these limitations, the framework provides a 
spatially explicit approach for integrating heterogeneous 
environmental observations with administrative education 
records. Its principal contribution lies in translating 
hazard-specific exposure assessments into school-level 
screening and intervention priorities while distinguishing 
environmental exposure from institutional susceptibility. 
Its application in Punjab demonstrates its potential 
for targeted educational adaptation planning and 
provides a foundation for further validation, refinement 
and application in other geographical contexts.

\section{Conclusion}

This study developed a multi-hazard geospatial framework for assessing environmental exposure and institutional vulnerability at individual school locations. By integrating gridded meteorological observations, multi-sensor satellite data and administrative education records, the framework establishes four complementary assessment pathways encompassing extreme heat, extreme rainfall, flood-related surface-water occurrence and wintertime atmospheric pollution. Its application to 52,196 public schools in Punjab, Pakistan, representing approximately 18.7 million enrolled students, demonstrates how regional environmental observations can be translated into institution-level screening and intervention priorities.

The application revealed substantial spatial heterogeneity across the four assessment pathways. The identification of 17 regional heatwave events and 46 extreme-rainfall events highlighted the recurrent nature of meteorological extremes and their geographically differentiated exposure patterns. The cumulative multi-hazard assessment, integrating the four pathways of extreme heat, extreme rainfall, flood-related surface-water occurrence and wintertime atmospheric pollution, identified 9,550 schools (18.30\% of the provincial school inventory) within the two highest intervention priority categories. More than half of these institutions were concentrated within five districts, demonstrating the potential value of geographically targeted adaptation planning. The School Flood Hazard Index (SFHI) provided complementary evidence of relative flood-related conditions, while the Composite Smog Index (CSI), combined with institutional indicators, extended the assessment to persistent wintertime atmospheric pollution and associated school vulnerability.
A central methodological contribution of the framework is the distinction between environmental exposure and institutional vulnerability. Schools experiencing comparable environmental conditions may exhibit different intervention requirements because of variations in infrastructure condition, essential-service provision and learning-space functionality. By incorporating hazard-specific institutional indicators and preserving the distinct interpretation of each assessment pathway, the framework avoids the indiscriminate aggregation of heterogeneous environmental processes into a single risk score. Its modular architecture provides a transparent basis for spatially differentiated vulnerability assessment and adaptation planning.

From a disaster risk reduction perspective, the framework supports a two-level approach to education-sector planning. District-level summaries can inform the geographical allocation of inspection and adaptation resources, while school-level classifications identify institutions warranting more detailed assessment. The incorporation of enrolled student populations alongside school counts further provides complementary information on the potential scale of intervention requirements.

The resulting classifications should nevertheless be interpreted as relative screening and decision-support outputs rather than validated predictions of physical damage, individual pollutant exposure or realised educational disruption. Limitations associated with environmental data resolution, satellite observation characteristics, administrative data completeness and methodological assumptions warrant further investigation. Future research should evaluate classification robustness through sensitivity analysis and strengthen empirical validation using independent environmental measurements, field-based infrastructure assessments and historical school damage and disruption records.

Overall, this study contributes to multi-hazard disaster risk assessment by establishing a modular, institution-centred geospatial approach that integrates Earth observation with sector-specific vulnerability indicators. Although demonstrated through its application in Punjab, the framework is designed to be adaptable to other geographical and institutional contexts, subject to the availability of comparable data and locally appropriate assessment criteria. It provides a foundation for targeted educational adaptation planning, climate-resilient school infrastructure and disaster risk reduction in data-constrained settings.
\section*{Acknowledgement}

\subsection*{Funding}

This study has been funded by UK International Development 
from the UK government; however, the views expressed do not 
necessarily reflect the UK government's official policies 
[Data and Research in Education- Research Consortium, 
funding number GB-GOV-1-300575].

\bibliography{sn-bibliography}%

@article{Prentice2024,
  author = {Prentice, Caitlin M. and Vergunst, Francis
            and Minor, Kelton and Berry, Helen L.},
  title = {Education outcomes in the era of global
           climate change},
  journal = {Nature Climate Change},
  year = {2024},
  volume = {14},
  pages = {214--224},
  doi = {10.1038/s41558-024-01945-z}
}

@article{Roth2023,
  author = {Roth, F. and Bauer-Marschallinger, B.
            and Tupas, M. E. and Reimer, C.
            and Salamon, P. and Wagner, W.},
  title = {Sentinel-1-based analysis of the severe
           flood over Pakistan 2022},
  journal = {Natural Hazards and Earth System Sciences},
  year = {2023},
  volume = {23},
  pages = {3305--3317},
  doi = {10.5194/nhess-23-3305-2023}
}

@techreport{UNICEF2025,
  author = {{UNICEF}},
  title = {Learning Interrupted: Global Snapshot of
           Climate-Related School Disruptions in 2024},
  institution = {United Nations Children's Fund},
  year = {2025},
  url = {https://www.unicef.org/reports/learning-interrupted-global-snapshot-2024}
}

@inproceedings{JavedIGARSS2026,
  author = {Javed, Hajra and Toor, Asfra Rizwan
            and Khalid, Zubair},
  title = {A Satellite-Derived Composite Smog Index
           for Quantifying Aerosol-Driven Solar
           PV Attenuation in Lahore},
  booktitle = {IEEE International Geoscience and Remote
               Sensing Symposium (IGARSS 2026)},
  year = {2026},
  address = {Washington, DC, USA},
  note = {Paper ID 4349}
}

@article{Lyapustin2018,
  author = {Lyapustin, Alexei and Wang, Yujie
            and Korkin, Sergey and Huang, Dong},
  title = {{MODIS} Collection 6 {MAIAC} algorithm},
  journal = {Atmospheric Measurement Techniques},
  volume = {11},
  pages = {5741--5765},
  year = {2018},
  doi = {10.5194/amt-11-5741-2018}
}

@article{Veefkind2012,
  author = {Veefkind, J. P. and others},
  title = {{TROPOMI} on the {ESA} Sentinel-5
           Precursor: A {GMES} mission for global
           observations of atmospheric composition
           for climate, air quality and ozone layer
           applications},
  journal = {Remote Sensing of Environment},
  volume = {120},
  pages = {70--83},
  year = {2012},
  doi = {10.1016/j.rse.2011.09.027}
}

@article{Saleem2023,
  author = {Saleem, Farhan and Zhang, Wenxia and
            Hina, Saadia and Zeng, Xiaodong and
            Ullah, Irfan and Bibi, Tehmina and
            Nnamdi, Dike Victor},
  title = {Population Exposure Changes to Mean and
           Extreme Climate Events Over {P}akistan
           and Associated Mechanisms},
  journal = {GeoHealth},
  volume = {7},
  number = {10},
  pages = {e2023GH000887},
  year = {2023},
  doi = {10.1029/2023GH000887}
}

@article{Hina2024,
  author = {Hina, Saadia and Saleem, Farhan and
            Hina, Alina and Ullah, Irfan and
            Bibi, Tehmina and Mahmood, Tariq},
  title = {Exploring Trends and Variability of
           Climate Change Indices in the
           Agro-Ecological Zones of {P}akistan
           and Their Driving Mechanisms},
  journal = {International Journal of Climatology},
  volume = {44},
  number = {10},
  pages = {3589--3612},
  year = {2024},
  doi = {10.1002/joc.8540}
}

@article{Funk2015,
  author = {Funk, Chris and Peterson, Pete and
            Landsfeld, Martin and Pedreros, Diego and
            Verdin, James and Shukla, Shraddhanand and
            others},
  title = {The Climate Hazards Infrared Precipitation
           with Stations---A New Environmental Record
           for Monitoring Extremes},
  journal = {Scientific Data},
  volume = {2},
  pages = {150066},
  year = {2015},
  doi = {10.1038/sdata.2015.66}
}

@article{Pekel2016,
  author = {Pekel, Jean-Francois and Cottam, Andrew
            and Gorelick, Noel and Belward, Alan S.},
  title = {High-Resolution Mapping of Global
           Surface Water and Its Long-Term Changes},
  journal = {Nature},
  volume = {540},
  pages = {418--422},
  year = {2016},
  doi = {10.1038/nature20584}
}

@article{Farr2007,
  author = {Farr, Tom G. and Rosen, Paul A. and
            Caro, Edward and others},
  title = {The Shuttle Radar Topography Mission},
  journal = {Reviews of Geophysics},
  volume = {45},
  number = {2},
  year = {2007},
  doi = {10.1029/2005RG000183}
}

@misc{CHIRTSERA5,
  author = {{Climate Hazards Center}},
  title = {{CHIRTS-ERA5}: Daily Maximum and
           Minimum Temperature Data},
  institution = {University of California,
                 Santa Barbara},
  year = {2024},
  doi = {10.15780/G2F08J},
  url = {https://www.chc.ucsb.edu/data/chirts-era5}
}

@article{Sharma2022,
  author = {Sharma, Ayushi and Andhikaputra, Gerry
            and Wang, Yu-Chun},
  title = {Heatwaves in South Asia: Characterization,
           Consequences on Human Health, and
           Adaptation Strategies},
  journal = {Atmosphere},
  volume = {13},
  number = {5},
  pages = {734},
  year = {2022},
  doi = {10.3390/atmos13050734}
}

@article{Barriopedro2023,
  author = {Barriopedro, David and García-Herrera,
            Ricardo and Ordóñez, Clara and
            Miralles, Diego G. and Salcedo-Sanz, Sancho},
  title = {Heat Waves: Physical Understanding
           and Scientific Challenges},
  journal = {Reviews of Geophysics},
  volume = {61},
  number = {2},
  pages = {e2022RG000780},
  year = {2023},
  doi = {10.1029/2022RG000780}
}

@article{Alexander2006,
  author = {Alexander, Lisa V. and Zhang, Xuebin and
            Peterson, Thomas C. and Caesar, John and
            Gleason, Byron and Klein Tank, Albert M. G.
            and others},
  title = {Global Observed Changes in Daily Climate
           Extremes of Temperature and Precipitation},
  journal = {Journal of Geophysical Research:
             Atmospheres},
  volume = {111},
  number = {D5},
  pages = {D05109},
  year = {2006},
  doi = {10.1029/2005JD006290}
}

@article{Zhang2011,
  author = {Zhang, Xuebin and Alexander, Lisa and
            Hegerl, Gabriele C. and Jones, Philip and
            Tank, Albert Klein and Peterson,
            Thomas C. and Trewin, Blair and
            Zwiers, Francis W.},
  title = {Indices for Monitoring Changes in Extremes
           Based on Daily Temperature and
           Precipitation Data},
  journal = {WIREs Climate Change},
  volume = {2},
  number = {6},
  pages = {851--870},
  year = {2011},
  doi = {10.1002/wcc.147}
}

@article{Macuha2023,
  author = {Macuha, Richmark},
  title = {Evaluating the Physical Vulnerability of
           Public School Buildings Against Flooding
           in Metro Manila, Philippines},
  journal = {ASEAN Engineering Journal},
  volume = {13},
  number = {2},
  pages = {101--106},
  year = {2023},
  doi = {10.11113/aej.v13.18959}
}

@article{Torres2012,
  author = {Torres, Ramon and Snoeij, Paul and
            Geudtner, Dirk and Bibby, David and
            Davidson, Malcolm and Attema, Evert
            and others},
  title = {GMES Sentinel-1 Mission},
  journal = {Remote Sensing of Environment},
  volume = {120},
  pages = {9--24},
  year = {2012},
  doi = {10.1016/j.rse.2011.05.028}
}

@article{Zhao2021,
  author = {Zhao, Jie and Pelich, Ramona and
            Hostache, Renaud and Matgen, Patrick
            and Cao, Senmao and Wagner, Wolfgang
            and Chini, Marco},
  title = {Deriving Exclusion Maps from C-Band
           {SAR} Time-Series in Support of
           Floodwater Mapping},
  journal = {Remote Sensing of Environment},
  volume = {265},
  pages = {112668},
  year = {2021},
  doi = {10.1016/j.rse.2021.112668}
}

@article{Moreira2021,
  author = {Moreira, Luana Lavagnoli and
            de Brito, Mariana Madruga and
            Kobiyama, Masato},
  title = {Review Article: A Systematic Review
           and Future Prospects of Flood
           Vulnerability Indices},
  journal = {Natural Hazards and Earth System Sciences},
  volume = {21},
  pages = {1513--1530},
  year = {2021},
  doi = {10.5194/nhess-21-1513-2021}
}

@book{OECD2008,
  author = {{OECD} and {European Commission,
             Joint Research Centre}},
  title = {Handbook on Constructing Composite
           Indicators: Methodology and User Guide},
  publisher = {OECD Publishing},
  address = {Paris},
  year = {2008},
  doi = {10.1787/9789264043466-en}
}

@article{Pal2023,
  author = {Pal, Anushree and Tsusaka, Takuji W.
            and Nguyen, Thi Phuoc Lai
            and Ahmad, Mokbul Morshed},
  title = {Assessment of Vulnerability and Resilience
           of School Education to Climate-Induced
           Hazards: A Review},
  journal = {Development Studies Research},
  year = {2023},
  volume = {10},
  number = {1},
  pages = {2202826},
  doi = {10.1080/21665095.2023.2202826}
}

@article{Gul2024,
  author = {Gul, Shehla and Khalil, Iqra and
            Hidayat, Komal},
  title = {Impact of 2022 Flood on Girls' Education:
           A Case Study of District {N}owshera,
           {K}hyber {P}akhtunkhwa, {P}akistan},
  journal = {International Journal of Disaster
             Risk Reduction},
  volume = {114},
  pages = {104988},
  year = {2024},
  doi = {10.1016/j.ijdrr.2024.104988}
}

@article{kappes2012,
  author = {Kappes, Melanie S. and Keiler, Margreth and
            von Elverfeldt, Kirsten and Glade, Thomas},
  title = {Challenges of analyzing multi-hazard risk:
           A review},
  journal = {Natural Hazards},
  year = {2012},
  volume = {64},
  number = {2},
  pages = {1925--1958},
  doi = {10.1007/s11069-012-0294-2}
}

@article{gill2014,
  author = {Gill, Joel C. and Malamud, Bruce D.},
  title = {Reviewing and visualizing the interactions
           of natural hazards},
  journal = {Reviews of Geophysics},
  year = {2014},
  volume = {52},
  number = {4},
  pages = {680--722},
  doi = {10.1002/2013RG000445}
}

@article{park2020,
  author = {Park, Jisung and Goodman, Joshua and
            Hurwitz, Michael and Smith, Jonathan},
  title = {Heat and Learning},
  journal = {American Economic Journal: Economic Policy},
  year = {2020},
  volume = {12},
  number = {2},
  pages = {306--339},
  doi = {10.1257/pol.20180612}
}

@article{park2021,
  author = {Park, R. Jisung and Behrer, A. Patrick
            and Goodman, Joshua},
  title = {Learning is inhibited by heat exposure,
           both internationally and within the United States},
  journal = {Nature Human Behaviour},
  year = {2021},
  volume = {5},
  pages = {19--27},
  doi = {10.1038/s41562-020-00959-9}
}

@article{shah2018,
  author = {Shah, Ashfaq Ahmad and Ye, Jingzhong
            and Pan, Lu and Ullah, Raza
            and Shah, Syed Irshad Ali
            and Fahad, Shah and Naz, Shaista},
  title = {Schools' flood emergency preparedness in
           {K}hyber {P}akhtunkhwa Province, {P}akistan},
  journal = {International Journal of Disaster Risk Science},
  year = {2018},
  volume = {9},
  pages = {181--194},
  doi = {10.1007/s13753-018-0175-8}
}

@article{shah2020,
  author = {Shah, Ashfaq Ahmad and others},
  title = {Measuring education sector resilience in the
           face of flood disasters in {P}akistan:
           An index-based approach},
  journal = {Environmental Science and Pollution Research},
  year = {2020},
  volume = {27},
  pages = {44106--44122},
  doi = {10.1007/s11356-020-10308-y}
}

@article{sunyer2015,
  author = {Sunyer, Jordi and others},
  title = {Association between traffic-related air pollution
           in schools and cognitive development in primary
           school children: A prospective cohort study},
  journal = {PLOS Medicine},
  year = {2015},
  volume = {12},
  number = {3},
  pages = {e1001792},
  doi = {10.1371/journal.pmed.1001792}
}

@article{lahoreAerosol2024,
  author = {Zeb, Bahadar and Alam, Khan and Khan, Rehana
            and Ditta, Allah and Iqbal, Rashid
            and Elsadek, Mohamed Farouk and Raza, Ahsan
            and Elshikh, Mohamed Soliman},
  title = {Characteristics and optical properties of
           atmospheric aerosols based on long-term
           {AERONET} investigations in an urban
           environment of {P}akistan},
  journal = {Scientific Reports},
  year = {2024},
  volume = {14},
  pages = {8548},
  doi = {10.1038/s41598-024-58981-0}
}

@techreport{unescoiiep2024,
  author = {Gagnon, Am{\'e}lie and Vargas Mesa,
            Germ{\'a}n and Sheldon, Ayeisha},
  title = {Multi-criteria decision analysis for site
           classification: Assessing natural hazard
           risks for planning the location of
           educational facilities},
  institution = {UNESCO International Institute
                 for Educational Planning},
  year = {2024},
  url = {https://www.iiep.unesco.org/en/publication/multi-criteria-decision-analysis-site-classification-assessing-natural-hazard-risks-planning}
}

@techreport{ortiz2026,
  author = {Ortiz, Diana and P{\'e}rez-N{\'u}{\~n}ez,
            Graciela and Poullain, Mat{\'i}as},
  title = {School-level climate risk analysis methodology},
  institution = {UNESCO International Institute
                 for Educational Planning},
  year = {2026},
  url = {https://www.iiep.unesco.org/en/publication/school-level-climate-risk-analysis-methodology}
}

@techreport{pakistanPDNA2022,
  author = {{Government of {P}akistan} and
            {Asian Development Bank} and
            {European Union} and
            {United Nations} and {World Bank}},
  title = {Pakistan Floods 2022:
           Post-Disaster Needs Assessment},
  institution = {Ministry of Planning, Development
                 and Special Initiatives},
  year = {2022},
  url = {https://www.undp.org/pakistan/publications/pakistan-floods-2022-post-disaster-needs-assessment-pdna}
}

@techreport{pmdMay2024,
  author = {{Pakistan Meteorological Department}},
  title = {Pakistan Monthly Climate Summary: May 2024},
  institution = {Government of Pakistan},
  year = {2024},
  url = {https://cdpc.pmd.gov.pk/Pakistan_Monthly_Climate_Summary_May_2024.pdf}
}

@techreport{pmdApril2025,
  author = {{Pakistan Meteorological Department}},
  title = {Pakistan Monthly Climate Summary: April 2025},
  institution = {Government of Pakistan},
  year = {2025},
  url = {https://cdpc.pmd.gov.pk/Pakistan_Monthly_Climate_Summary_Apr_2025.pdf}
}

@techreport{pmdJune2025,
  author = {{Pakistan Meteorological Department}},
  title = {Pakistan Monthly Climate Summary: June 2025},
  institution = {Government of Pakistan},
  year = {2025},
  url = {https://cdpc.pmd.gov.pk/Pakistan_Monthly_Climate_Summary_Jun_2025.pdf}
}

@techreport{pmdSeptember2021,
  author = {{Pakistan Meteorological Department}},
  title = {Pakistan Monthly Climate Summary:
           September 2021},
  institution = {Government of Pakistan},
  year = {2021},
  url = {https://cdpc.pmd.gov.pk/Pakistan_Monthly_Climate_Summary_September_2021.pdf}
}

@techreport{pmdMonsoon2022,
  author = {{Pakistan Meteorological Department}},
  title = {Pakistan Monsoon 2022 Rainfall Update},
  institution = {Government of Pakistan},
  year = {2022},
  url = {https://cdpc.pmd.gov.pk/Monsoon_2022_update/Pakistan_Monsoon_2022_Rainfall_Update.pdf}
}

@techreport{pmdJuly2023,
  author = {{Pakistan Meteorological Department}},
  title = {Pakistan Monthly Climate Summary: July 2023},
  institution = {Government of Pakistan},
  year = {2023},
  url = {https://cdpc.pmd.gov.pk/Pakistan_Monthly_Climate_Summary_July_2023.pdf}
}

@misc{pdmaRainfall2025,
  author = {{Provincial Disaster Management Authority Punjab}},
  title = {Rainfall Reports and Weather Alerts: July 2025},
  year = {2025},
  url = {https://pdma.punjab.gov.pk/rainfall_report}
}

@techreport{unosat2022,
  author = {{United Nations Satellite Centre}},
  title = {Preliminary Satellite Derived Flood Evolution
           Assessment, Islamic Republic of Pakistan,
           11 October 2022},
  institution = {United Nations Institute for Training
                 and Research},
  year = {2022},
  number = {3400},
  url = {https://unosat.org/products/3400}
}

@techreport{unosat2025SAR,
  author = {{United Nations Satellite Centre}},
  title = {Satellite-detected Flood Extent in Punjab
           Province, Pakistan, 10 July 2025},
  institution = {United Nations Institute for Training
                 and Research},
  year = {2025},
  number = {4147},
  url = {https://unosat.org/products/4147}
}

@techreport{unosat2025Optical1,
  author = {{United Nations Satellite Centre}},
  title = {Satellite-detected Water Extent in Pakistan,
           11 July 2025},
  institution = {United Nations Institute for Training
                 and Research},
  year = {2025},
  number = {4148},
  url = {https://unosat.org/products/4148}
}

@techreport{unosat2025Optical2,
  author = {{United Nations Satellite Centre}},
  title = {Satellite-detected Water Extent in Pakistan,
           31 July 2025},
  institution = {United Nations Institute for Training
                 and Research},
  year = {2025},
  number = {4163},
  url = {https://unosat.org/products/4163}
}

@techreport{epaSOE2025,
  author = {{Environment Protection Department Punjab}},
  title = {State of Environment Report 2025},
  institution = {Government of Punjab},
  year = {2026},
  url = {https://epd.punjab.gov.pk/system/files/SOE%20final%202025%2020.06.2026.pdf}
}

@misc{epaSchools2024,
  author = {{Environmental Protection Agency Punjab}},
  title = {Closure or Shifting to Online Mode by Schools
           up to Higher Secondary Level},
  year = {2024},
  url = {https://epd.punjab.gov.pk/node/6257}
}

@misc{epaRestrictions2024,
  author = {{Environmental Protection Agency Punjab}},
  title = {Order for Restrictions on Commercial Markets
           and Outdoor Activities in Districts of Lahore,
           Faisalabad, Gujranwala and Multan},
  year = {2024},
  url = {https://epd.punjab.gov.pk/node/6260}
}

@article{Alexander2019,
  author = {Alexander, Lisa V. and Fowler, Hayley J.
            and Bador, Margot and Behrangi, Ali
            and Donat, Markus G. and Dunn, Robert
            and Funk, Chris and Goldie, James
            and Lewis, Elizabeth and Rog{\'e}, Marine},
  title = {On the Use of Indices to Study Extreme
           Precipitation on Sub-Daily and Daily Timescales},
  journal = {Environmental Research Letters},
  volume = {14},
  number = {12},
  pages = {125008},
  year = {2019},
  doi = {10.1088/1748-9326/ab51b6}
}

@article{Liaqut2023,
  author = {Liaqut, Anum and Tariq, Salman
            and Younes, Isma},
  title = {A study on optical properties,
           classification, and transport of aerosols
           during the smog period over {S}outh {A}sia
           using remote sensing},
  journal = {Environmental Science and Pollution Research},
  year = {2023},
  volume = {30},
  number = {26},
  pages = {69096--69121},
  doi = {10.1007/s11356-023-27047-5}
}

@article{Holloway2025,
  author = {Holloway, Tracey and Bratburd, Jennifer R.
            and Fiore, Arlene M. and Kerr, Gaige H.
            and Mao, Jingqiu},
  title = {Satellite data to support air quality
           assessment and management},
  journal = {Journal of the Air \& Waste Management Association},
  year = {2025},
  volume = {75},
  number = {6},
  pages = {429--463},
  doi = {10.1080/10962247.2025.2484153}
}

@techreport{WorldBank2022PDNA,
  author      = {{World Bank}},
  title       = {Pakistan Floods 2022: Post-Disaster
                 Needs Assessment -- Main Report},
  institution = {World Bank Group},
  address     = {Washington, DC},
  year        = {2022},
  number      = {178949},
  url         = {https://documents.worldbank.org/curated/en/099910201032325572}
}

@article{zeb2024,
  author  = {Zeb, B. and Alam, K. and Khan, R. and others},
  title   = {Characteristics and optical properties of atmospheric aerosols based on long-term {AERONET} investigations in an urban environment of {Pakistan}},
  journal = {Scientific Reports},
  volume  = {14},
  pages   = {8548},
  year    = {2024},
  doi     = {10.1038/s41598-024-58981-0},
  url     = {https://doi.org/10.1038/s41598-024-58981-0}
}

\end{document}